\documentclass[twocolumn,dvipsnames]{aastex701}
\usepackage[T1]{fontenc}
\usepackage[utf8]{inputenc}
\usepackage[english]{babel}
\usepackage{amssymb}
\usepackage{amsmath}
\usepackage{esint}
\usepackage{bm}
\usepackage{hyperref}
\usepackage{bookmark}
\usepackage{xcolor}
\usepackage{lipsum}

\DeclareMathAlphabet{\mathup}{OT1}{\familydefault}{m}{n}
\newcommand\diff{\mathop{}\!\mathup{d}}

\usepackage[shortcuts]{extdash}

\begin{document}
\title{You can teach an old limb darkening law new tricks: Development of a modified four-parameter intensity profile with guaranteed physical validity and efficient sampling}

\author[0000-0002-3286-3543]{Ellen M. Price}
\email{emprice@uchicago.edu}
\affiliation{Department of Astronomy, University of Chicago, 5640 South Ellis Ave., Chicago, IL 60637, USA}

\author[0000-0003-0638-3455]{Leslie A. Rogers}
\email{larogers@uchicago.edu}
\affiliation{Department of Astronomy, University of Chicago, 5640 South Ellis Ave., Chicago, IL 60637, USA}

\shortauthors{Price \& Rogers}
\shorttitle{Modified four-parameter limb darkening}

\begin{abstract}
Models of exoplanet transits depend significantly on the stellar intensity profile. While stellar models can predict the intensity profile as a function of wavelength and angle, common practice involves using these models to inform a Bayesian prior and fitting for the exact values of limb darkening coefficients alongside other parameters of interest. Sampling limb darkening coefficients randomly will frequently produce non-physical intensity profiles, however, and discarding the invalid samples leads to low sampling efficiency with MCMC. We develop an intensity profile similar in form to that of \citet{Claret2000} that meets all three conditions for a physical intensity profile given by \citet{Kipping2016} by construction. We show that this law performs as well as or better than the \citet{Claret2000} law across a wide range of stellar parameters. We also derive a sampling procedure for the new law, suitable for use in Markov chain Monte Carlo, that fully explores the parameter space.
\end{abstract}


\section{Introduction}

\noindent Limb darkening refers to the well-known phenomenon in which the limb, or edge, of a star appears dimmer than its center.
There exists a long history of parameterizing limb darkening, generally as a function of $\mu$, the cosine of the angle between the stellar surface normal vector and the observer's line of sight. A linear law can be derived from simple radiative transfer theory \citep[e.g.,][]{Kopal1946}, but, as stellar atmosphere models have improved, the benefits of nonlinear laws have become clear. Among these are a polynomial law \citep{Kopal1950}, third-order law \citep{vantVeer1960}, logarithmic law \citep{Klinglesmith+1970}, square root law \citep{DiazCordoves+1992}, exponential law \citep{Claret+2003}, and power law \citep{Morello+2017}. \citet{Claret2000} proposes a limb darkening law with four free parameters that has been shown \citep[e.g.,][]{Sing2010,Magic+2015,Morello+2017} to best reproduce model intensities across many cases\footnote{\citet{Morello+2017} find that the power law outperforms the \citet{Claret2000} law in some cases. Since the true stellar intensity is not generally known, we will emphasize finding a limb darkening law that works well across most stellar parameters and wavebands.}, particularly near the limb at $\mu = 0$. 

\begin{figure*}
    \includegraphics[width=\linewidth]{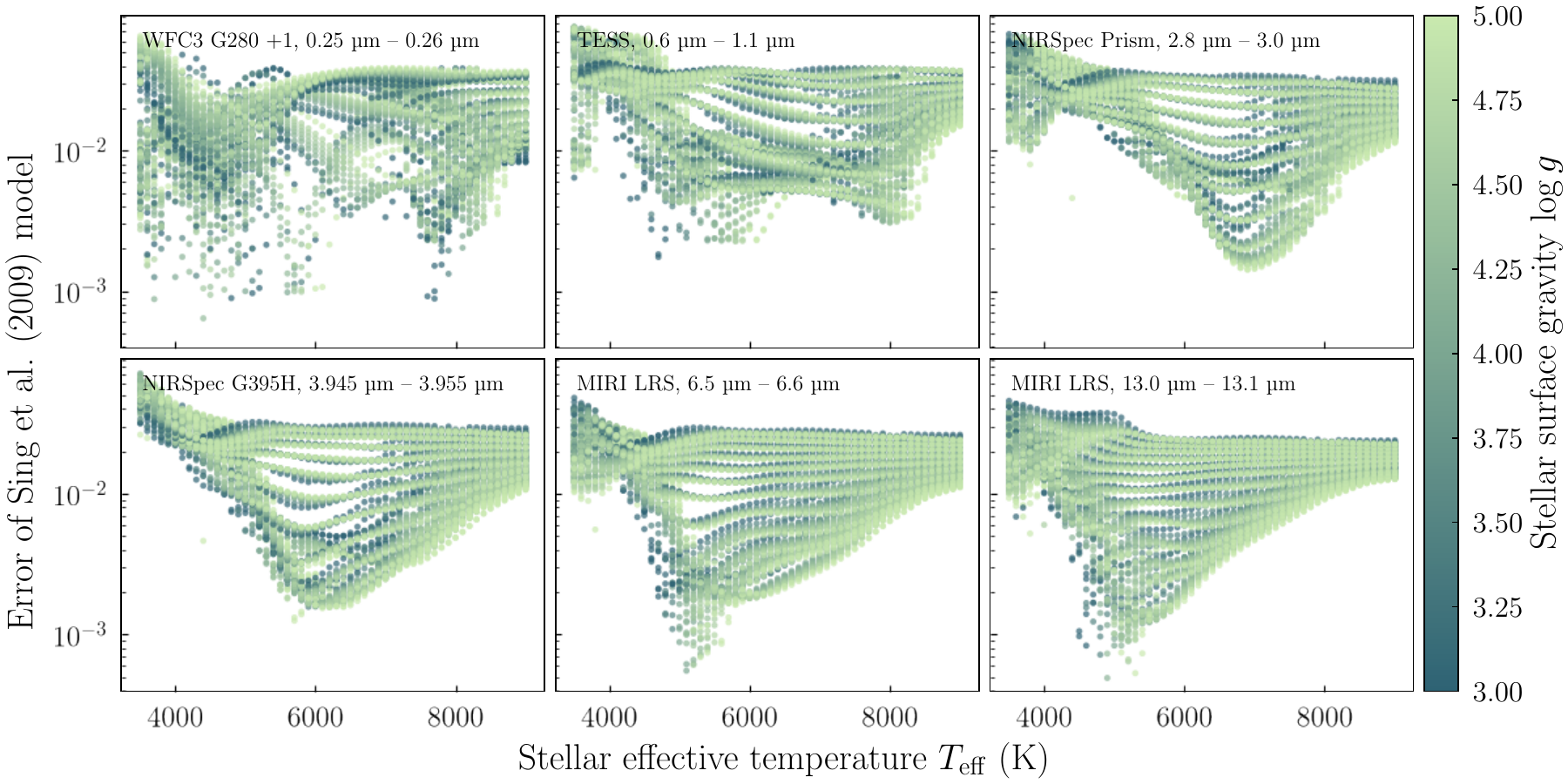}
    \caption{Absolute $L^2$ error of the \cite{Sing+2009} three-parameter limb darkening profile when fit over the entire range of $\mu \in \left[0, 1\right]$, as a function of stellar effective temperature and surface gravity. Particularly at low $T_\text{eff}$, the $L^2$ error is well above 1\%. While \cite{Sing+2009} does not recommend fitting near the limb, we use this result to motivate the utility of a limb darkening law that fits well across all $\mu$.}
    \label{fig:sing-error}
\end{figure*}

\citet{Sing+2009} has advocated for fitting only away from the limb, where $\mu > \mu_\text{min}$ for some cutoff value $\mu_\text{min}$. The \cite{Sing+2009} three-parameter law drops the $\mu^{1/2}$ term of the \citet{Claret2000} four-parameter law. We demonstrate in Figure~\ref{fig:sing-error} that the three-parameter law loses accuracy when fit over the full range of $\mu \in \left[0, 1\right]$. While some scientific results do not strongly depend on the star's intensity profile near the limb, a more accurate treatment near the limb may be important in other cases (e.g., any application relying on detailed analysis of transit ingress and egress).

Accurately modeling planetary transits requires accurately modeling the stellar limb darkening, because the stellar intensity within the projected area of the planet sets the transit depth. In general, limb darkening will tend to round out the transit shape \citep{Winn2010}, and inaccurately modeling the stellar intensity can lead to biased values of the planet's apparent radius \citep{Espinoza+2015,Morello+2017,Coulombe+2024}. Because of the potential for bias, limb darkening parameters are not generally fixed when fitting transit light curves. Numerical models of transit light curves \citep[e.g.,][]{exofast,batman,pytransit,ellc} have widespread support for a variety of limb darkening laws. If the host star's properties (such as effective temperature, surface gravity, and metallicity) are known independently, stellar models may provide a Bayesian prior on the coefficients of a chosen limb darkening law for a particular star, thereby focusing computational effort in a favorable region of the parameter space.

\begin{figure*}
    \includegraphics[width=\linewidth]{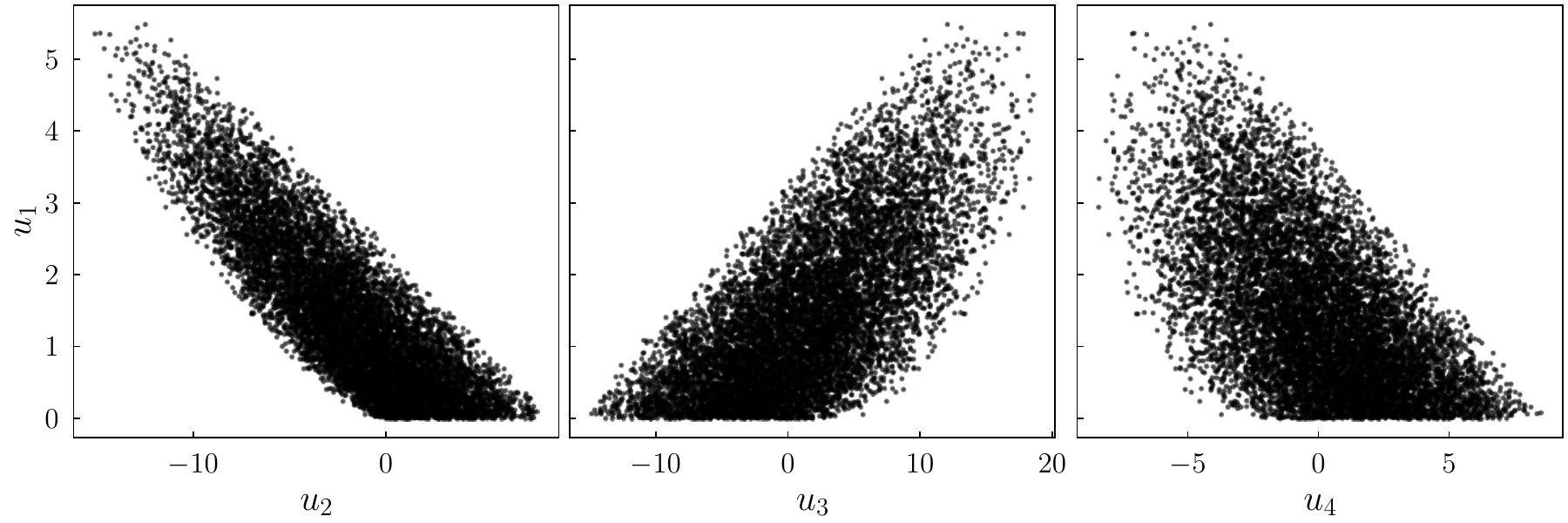}
    \caption{Random samples of the \citet{Claret2000} limb darkening law coefficients from an approximate bounding cube that meet the validity criteria in Equations~\eqref{eqn:cond1} and \eqref{eqn:cond2}; the criterion in Equation~\eqref{eqn:cond3} is met by construction when $u_1 > 0$.}
    \label{fig:claret-valid}
\end{figure*}

However, for many common limb darkening laws, not all combinations of limb darkening parameters are physically valid.
We follow \citet{Kipping2016} in stating the following three criteria for a physical limb darkening profile:
\begin{equation}
    I\!\left(\mu\right) \geq 0~\forall \mu \in \left[0,1\right]
    \tag{I}
    \label{eqn:cond1}
\end{equation}
\begin{equation}
    \partial_\mu I\!\left(\mu\right) > 0~\forall \mu \in \left[0,1\right]
    \tag{II}
    \label{eqn:cond2}
\end{equation}
\begin{equation}
    \lim\limits_{\mu \rightarrow 0^+} \partial^2_\mu I\!\left(\mu\right) < 0
    \tag{III}
    \label{eqn:cond3}
\end{equation}
That is, we require the intensity to be everywhere nonnegative, to be monotonically increasing with $\mu$, and to have a negative curl at the limb of the star. Historically, Monte Carlo sampling on a computer is a much more recent development than limb darkening laws themselves, so ease of sampling was not taken into account when developing any of the parameterizations mentioned above. For example, consider drawing random coefficients for the \citet{Claret2000} limb darkening law. We generated samples of $u_1 \sim \mathcal{U}\!\left[0, 5.5\right]$, $u_2 \sim \mathcal{U}\!\left[-16, 8\right]$, $u_3 \sim \mathcal{U}\!\left[-15, 19\right]$, and $u_4 \sim \mathcal{U}\!\left[-9, 9\right]$, where $\mathcal{U}\left[a, b\right]$ denotes the uniform distribution on the interval $\left[a, b\right]$. (These distributions only approximate a uniform bounding cube; analytic bounds are not currently known.) We discarded the samples that did not meet the physical validity criteria in Equations~\eqref{eqn:cond1} and \eqref{eqn:cond2}; the criterion of Equation~\eqref{eqn:cond3} is met by design when $u_1 > 0$. Only 0.042\% of the samples met all criteria. We plot the valid samples in Figure~\ref{fig:claret-valid}, noting the nontrivial shape of the valid region.

For the two- and three-parameter laws, \citet{Kipping2013} and \citet{Kipping2016} derive computationally-efficient variable transforms that allow straightforward sampling from the physical area of parameter space. In the two-parameter case, the result is particularly elegant: Two uniformly-sampled coefficients $q_1, q_2 \in \left[0, 1\right]$ exactly span the physical region of parameter space. When the number of free parameters grows from two to three, exact sampling from the physical parameter space is no longer possible, though \citet{Kipping2016} derive an excellent approximate approach. To our knowledge, no efficient sampling procedure exists for the four-parameter law of \citet{Claret2000}.

In this paper, we develop a new four-parameter limb darkening parameterization that is approximately as accurate as the \citet{Claret2000} law and meets all three criteria in Equations~\eqref{eqn:cond1}, \eqref{eqn:cond2}, and \eqref{eqn:cond3} by construction for any values of its free parameters. We derive the new law in Section~\ref{sec:derivation}, evaluate its accuracy in Section~\ref{sec:evaluation}, and give notes on its practical implementation in Section~\ref{sec:implementation}. We summarize and conclude in Section~\ref{sec:summary}.

\section{Derivation}
\label{sec:derivation}

\noindent Below, we derive the new limb darkening law and an efficient sampling procedure, suitable for exploration with Markov chain Monte Carlo with or without a Bayesian prior.

\subsection{Limb darkening law}

\noindent We want to build a polynomial that meets the validity criteria in Equations~\eqref{eqn:cond1}, \eqref{eqn:cond2}, and \eqref{eqn:cond3} by construction. We begin with a polynomial with four terms,
\begin{equation}
    p\!\left(\mu\right) = a_0 + a_1 \mu^{1/4} + a_2 \mu^{1/2} + a_3 \mu^{3/4}.
\end{equation}
We transform $p$ to an auxiliary function $g$,
\begin{align}
    g\!\left(\mu\right) ={}& \int\limits_0^\mu \left(\mu^\prime\right)^{-1/2} p\!\left(\mu^\prime\right)^2 \diff \mu^\prime \\
    ={}& 2 a_0^2 \mu^{1/2} + \frac{8}{3} a_0 a_1 \mu^{3/4} + \left(a_1^2 + 2 a_0 a_2\right) \mu \nonumber\\ {}& + \frac{8}{5} \left(a_1 a_2 + a_0 a_3\right) \mu^{5/4} + \frac{2}{3} \left(a_2^2 + 2 a_1 a_3\right) \mu^{3/2} \nonumber\\ {}& + \frac{8}{7} a_2 a_3 \mu^{7/4} + \frac{1}{2} a_3^2 \mu^2,
    \label{eqn:g}
\end{align}
Because it is the cumulative integral of a function that is everywhere nonnegative, $g$ is a nonnegative, monotonic function. It also has the nice property that it contains the same powers of $\mu$ as the \citet{Claret2000} limb darkening law ($\mu^{1/2}$, $\mu^1$, $\mu^{3/2}$, and $\mu^2$), plus additional intermediate powers. We stress that, while this function has more terms than the \citet{Claret2000} intensity profile, it has the same number of free parameters.

By construction, the function $g$ already meets two of the three criteria for a physical limb darkening profile. We can verify \textit{a posteriori} that the curl at the edge of the stellar disk is negative; we find
\begin{align}
    g^{\prime\prime}\!\left(\mu\right) &= \frac{\diff}{\diff \mu} \left[\mu^{-1/2} p\!\left(\mu\right)^2\right] \\
    &= -\frac{1}{2} a_0^2 \mu^{-3/2} + \mathcal{O}\!\left(\mu^{-5/4}\right),
\end{align}
so $g^{\prime\prime}\!\left(0\right) < 0$ if $a_0 \neq 0$.

$g\!\left(0\right) = 0$ and $g\!\left(1\right) > 0$ by construction, but we want to scale and normalize to form the final stellar intensity profile. Before continuing, we make the transformation $a_0 \rightarrow 1$, $a_1 \rightarrow a_1 / a_0$, $a_2 \rightarrow a_2 / a_0$, and $a_3 \rightarrow a_3 / a_0$, reducing the number of free parameters by one in the normalized form and ensuring a negative curl at the limb. The final stellar intensity is given by
\begin{equation}
    f\!\left(\mu\right) = f_0 + \left(1 - f_0\right) g\!\left(\mu\right) / g\!\left(1\right)
    \label{eqn:f}
\end{equation}
with $a_0 = 1$ fixed. $f_0$, the fourth and final free parameter, is simply the intensity at the limb of the star. The function $f$ meets all three criteria for a physical limb darkening profile for any values of $a_1, a_2, a_3 \in \mathbb{R}$ and $f_0 \in \left[0, 1\right]$.

\subsection{Efficient and uninformative sampling}

\noindent When a prior (e.g., based on stellar atmosphere models) is available, sampling the $a_i$ may be sufficient, but exploring $\left[0,1\right] \times \mathbb{R}^3$ is not possible with an uninformed, proper prior. We continue the derivation to find a set of coefficients that can be sampled efficiently and, if desired, uninformatively across the entire parameter space.

\begin{figure}
    \includegraphics[width=\linewidth]{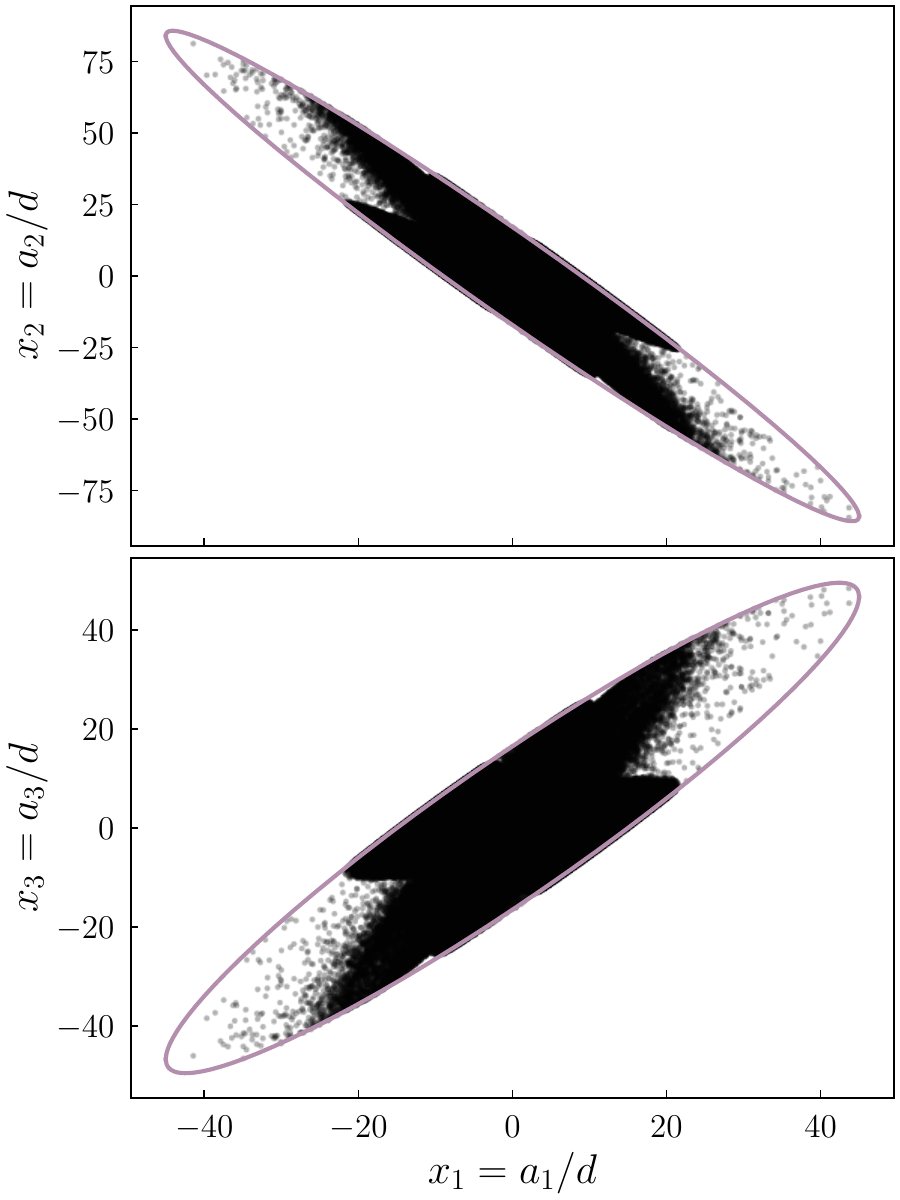}
    \caption{Validation of the bounds of $x_1$, $x_2$, and $x_3$ given in Equations~\eqref{eqn:x1min}, \eqref{eqn:x1max}, \eqref{eqn:x2min}, \eqref{eqn:x2max}, \eqref{eqn:x3min}, and \eqref{eqn:x3max}. For the purposes of sampling the $a_i$ for this plot, it is important to consider both the positive and negative square root of $g\!\left(1\right)$ in computing $d$. The high density of points in these plots is due to low sampling efficiency in some regions of the parameter space when the $a_i$ coefficients are sampled directly.}
    \label{fig:x1_vs_x2_vs_x3}
\end{figure}

Because Equation~\eqref{eqn:g} is quadratic in the coefficients $a_i$, we can distribute the normalization by $g\!\left(1\right)$ in Equation~\eqref{eqn:f} onto each coefficient. Let $x_i = a_i / d$, where $d = \sqrt{g\!\left(1\right)}$, be a new set of coefficients. The $x_i$ are now a nontrivial combination of the $a_i$, but they span a finite range of parameter space. Analytic bounds on the $x_i$ are derived in Appendix~\ref{adx:bounds}, and we verify these bounds in Figure~\ref{fig:x1_vs_x2_vs_x3}.

\begin{figure}
    \includegraphics[width=\linewidth]{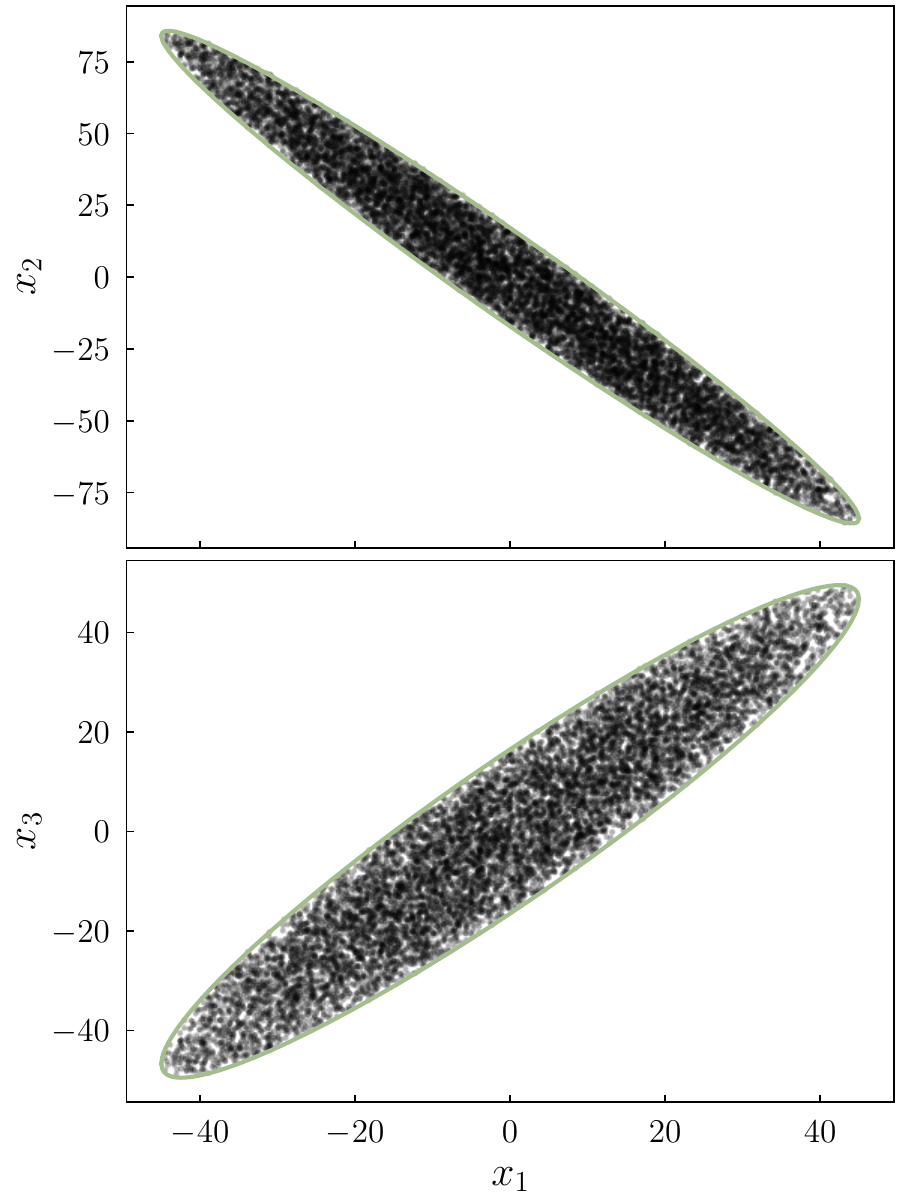}
    \caption{Values of $x_1$, $x_2$, and $x_3$ sampled uninformatively according to the procedure above. In green, we show the analytic bounding regions.}
    \label{fig:sampled_x1_x2_x3}
\end{figure}

From the bounds given in Appendix~\ref{adx:bounds}, a simple mapping
\begin{equation}
    x_i = x_{i,\text{min}} + u_i \left(x_{i,\text{max}} - x_{i,\text{min}}\right)
\end{equation}
can be used if the sampling density is unimportant (for example, when fitting to model data using Levenberg-Marquardt), where $u_i \in \left[0, 1\right]$. However, when sampling probabilistically, such as with Markov chain Monte Carlo, a prior that ensures uniform exploration of the allowed parameter space is needed. We derive the relevant probability distributions in Appendix~\ref{adx:distributions}. The procedure for sampling the $x_i$ uniformly involves the following steps:
\begin{enumerate}
    \item Draw three standard uniform variates, $u_1, u_2, u_3 \sim \mathcal{U}\!\left[0, 1\right]$.
    \item Use Equation~\eqref{eqn:x1} to compute $x_1$ from $u_1$.
    \item Use $x_1$ and Equation~\eqref{eqn:p2} to draw samples of $x_2 \sim \mathcal{U}\!\left[x_{2,\text{min}}, x_{2,\text{max}}\right]$ until $p\!\left(x_2 | x_1\right) \geq u_2$ (rejection sampling).
    \item Use Equation~\eqref{eqn:x3} to compute $x_3$ from $x_1$, $x_2$, and $u_3$.
\end{enumerate}
In Figure~\ref{fig:sampled_x1_x2_x3}, we verify that this procedure produces samples exclusively within the bounding region, as expected; the marginal distributions of each $x_i$ are also consistent with their theoretical distributions when sampled this way. While some areas of the allowed regions in Figure~\ref{fig:x1_vs_x2_vs_x3} are difficult to reach by randomly sampling the $a_i$ coefficients and then normalizing, the densities in Figure~\ref{fig:sampled_x1_x2_x3} are smooth and cover the entire parameter space with fewer samples. We provide a Python implementation of the sampling procedure above on GitHub.\footnote{The full source code is available at \url{https://github.com/emprice/fantastic-four} and uniquely identified by the DOI \href{https://dx.doi.org/10.5281/zenodo.24761719}{\texttt{10.5281/zenodo.24761719}}.}

\begin{figure}
    \includegraphics[width=\linewidth]{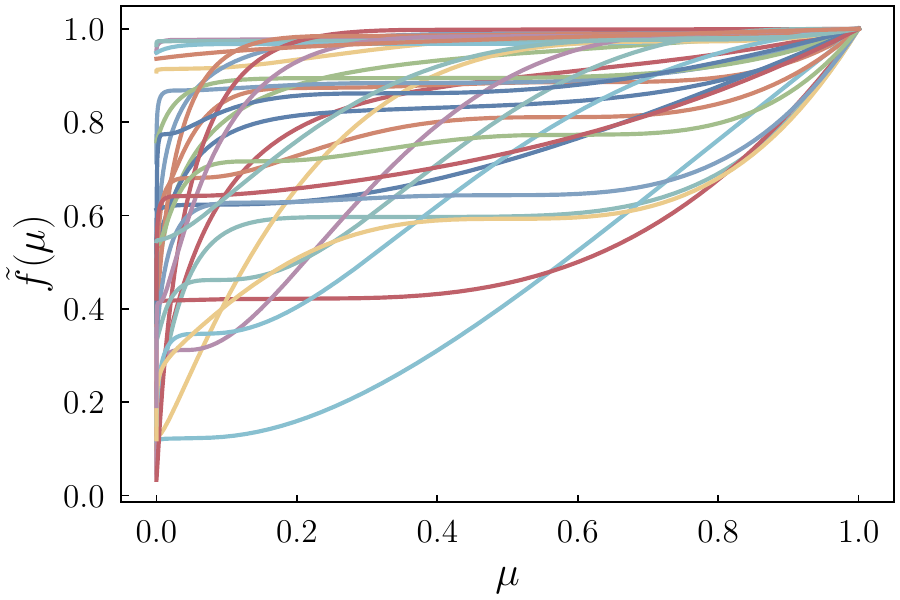}
    \caption{Random intensity profiles drawn from the uninformative prior, using the procedure outlined above. All of these functions meet the three criteria of Equations~\eqref{eqn:cond1}, \eqref{eqn:cond2}, and \eqref{eqn:cond3}.}
    \label{fig:prior_samples}
\end{figure}

We will formally define the normalized versions of Equations~\eqref{eqn:g} and \eqref{eqn:f} by
\begin{align}
    \tilde{g}\!\left(\mu\right) ={}& 2 x_0^2 \mu^{1/2} + \frac{8}{3} x_0 x_1 \mu^{3/4} + \left(x_1^2 + 2 x_0 x_2\right) \mu \nonumber\\ {}& + \frac{8}{5} \left(x_1 x_2 + x_0 x_3\right) \mu^{5/4} + \frac{2}{3} \left(x_2^2 + 2 x_1 x_3\right) \mu^{3/2} \nonumber\\ {}& + \frac{8}{7} x_2 x_3 \mu^{7/4} + \frac{1}{2} x_3^2 \mu^2
\end{align}
and
\begin{equation}
    \tilde{f}\!\left(\mu\right) = f_0 + \left(1 - f_0\right) \tilde{g}\!\left(\mu\right),
\end{equation}
where $x_0 \equiv 1 / \tilde{d}$ and
\begin{widetext}
\begin{equation}
    \tilde{d} = -\frac{210}{140 x_1 + 105 x_2 + 84 x_3 + \sqrt{-245 \left(-90 + 10 x_1^2 + 24 x_1 x_2 + 15 x_2^2\right) - 840 \left(7 x_1 + 9 x_2\right) x_3 - 3969 x_3^2}}.
\end{equation}
\end{widetext}
We show a several random draws of $\tilde{f}$ from the uninformative prior in Figure~\ref{fig:prior_samples}.


\section{Evaluation}
\label{sec:evaluation}

We will now show that our new limb darkening law performs about as well as or better than the \citet{Claret2000} law across a broad range of parameter space and stellar atmosphere models.

\subsection{Comparison to existing limb darkening laws}

\noindent Here, we compare the accuracy of the new four-parameter limb darkening law in reproducing model stellar intensity profiles to that of the well-known \citet{Claret2000} law. We consider three different metrics for comparing the two laws: the absolute $L^2$ residual between the best-fit profile and the underlying model data; the absolute $L^\infty$ residual between the best-fit profile and the model data; and the ratio of the disk-integrated fluxes of the best-fit profile and the model data. The absolute residuals give a sense for how well each model reproduces the $\mu$-dependent intensity; the disk-integrated flux ratio is an additional check inspired by \citet{Claret2000}.

All model intensity profiles are computed from the MPS-ATLAS Set 2 \citep{Kostogryz+2022,Kostogryz+2023} stellar atmosphere models, which have dense stellar parameter coverage. For each instrument tested, we use \texttt{exotic-ld} \citep{Grant+2024} to compute the wavelength-integrated intensity inside the indicated wavelength range, weighted by the instrument's throughput. We fit each limb darkening profile to the intensity data using SciPy \citep{scipy} \texttt{curve\_fit}. Since the \citet{Claret2000} coefficients are not box-bounded, we use the Levenberg-Marquardt implementation \citep{More1978} and initial guess of all coefficients equal to zero. The parameters of our new model, on the other hand, can be box-bounded if fit in the $u_i$ space (see Equations~\eqref{eqn:x1min} to \eqref{eqn:x3max}), so we use the trust region reflective algorithm \citep{Branch+1999} and an initial guess of all parameters equal to $1/2$.

\begin{figure*}
    \includegraphics[width=\linewidth]{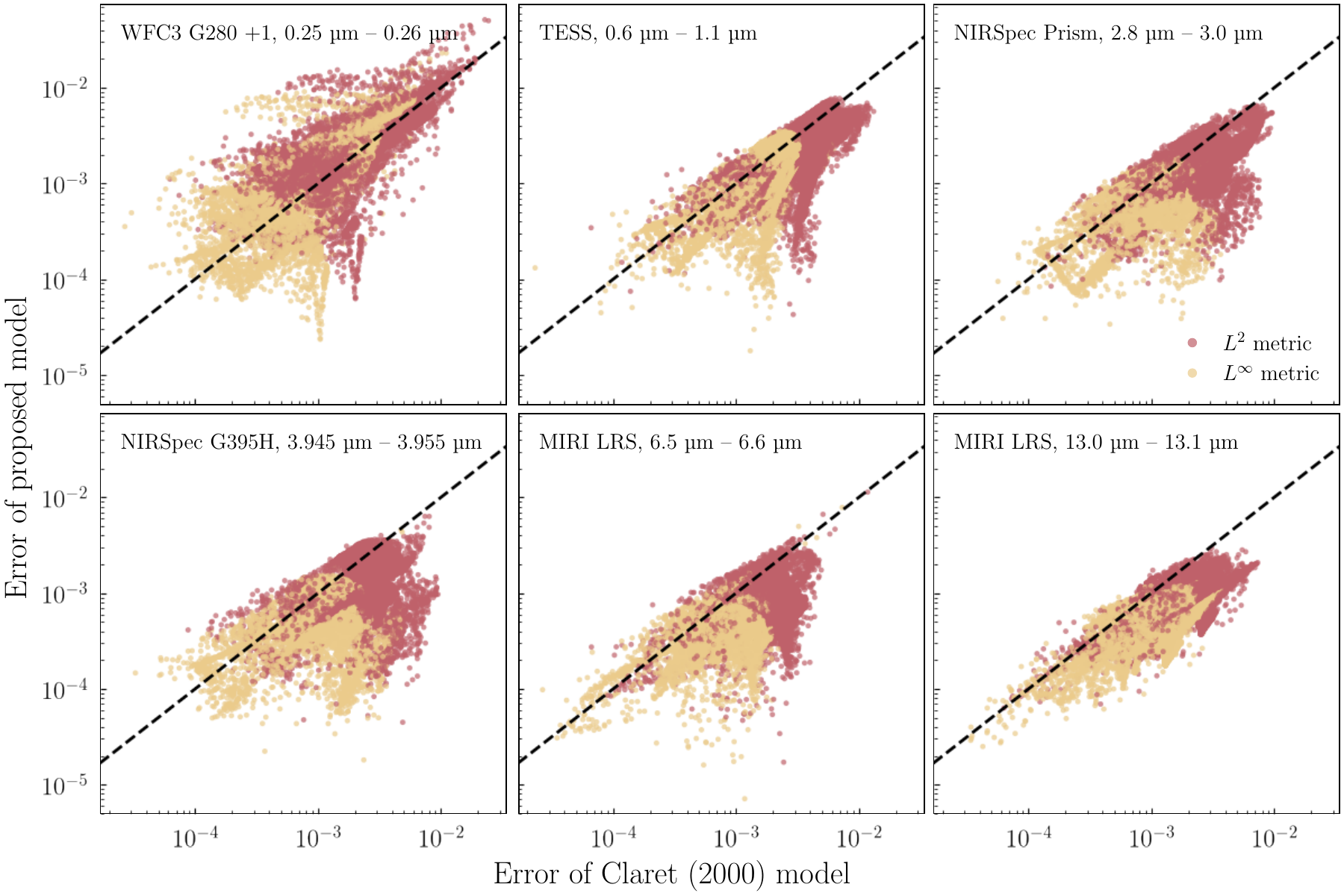}
    \caption{Comparison of the $L^2$ (red) and $L^\infty$ (yellow) error of our new limb darkening law (vertical axis) and that of \citet{Claret2000} (horizontal axis) across a range of $T_\text{eff}$, $\log{g}$, and $\left[M/H\right]$ and in several simulated bandpasses. The black, dashed line is $y = x$, where the two laws' metrics are equal; models that fall above the line are better represented by the \citet{Claret2000} law, and those below it are better represented by ours.}
    \label{fig:claret_ssr_compare}
\end{figure*}

First, we take the absolute residuals between the best-fit limb darkening profile and the model intensities. We compare both the $L^2$ and $L^\infty$ metrics, defined by
\begin{equation}
    \lVert \Delta y \rVert_2 = \left(\sum\limits_k \left(y_{k,\text{fit}} - y_{k,\text{model}}\right)^2\right)^{1/2}
\end{equation}
and
\begin{equation}
    \lVert \Delta y \rVert_\infty = \max\limits_k{\lvert y_{k,\text{fit}} - y_{k,\text{model}} \rvert},
\end{equation}
respectively; here, $y_{k,\text{fit}}$ is the limb darkening intensity profile and $y_{k,\text{model}}$ is the value from the stellar atmosphere model, both evaluated at some $\mu_k$. In Figure~\ref{fig:claret_ssr_compare}, we show these metrics for the two laws across a wide range of stellar parameter space: 3500~K $\leq T_\text{eff} \leq$ 9000~K, $3 \leq \log{g} \leq 5$, and $-5 \leq \left[M/H\right] \leq 1.5$. We also give the fraction of cases in which our new limb darkening profile outperforms the \citet{Claret2000} law, as measured by the $L^2$ metric of the residuals, in Table~\ref{tbl:resid-frac}. We find that our law always does about as well as the \citet{Claret2000} one and does better as wavelengths become redder. By the longest wavelengths of 13~\textmu m, our new law outperforms the \citet{Claret2000} law in the $L^2$ metric in 96\% of trials.

\begin{deluxetable}{lrrR}
    \caption{Fraction of models fit with our new limb darkening law that have lower $L^2$ residual compared to the fit with the \citet{Claret2000} law. All model intensities were derived from the MPS-ATLAS Set 2 \citep{Kostogryz+2022,Kostogryz+2023} stellar atmosphere models, weighted by the instrument's throughput, and clipped to the indicated wavelength range. \label{tbl:resid-frac}}
    \tablehead{\colhead{Instrument} & \multicolumn2c{Wavelength range} & \colhead{Fraction}}
    \startdata
    WFC3 G280 +1 & $0.25$~\textmu m & $0.26$~\textmu m & 0.45 \\
    TESS & $0.6$~\textmu m & $1.1$~\textmu m & 0.61 \\
    NIRSpec Prism & $2.8$~\textmu m & $3.0$~\textmu m & 0.74 \\
    NIRSpec G395H & $3.945$~\textmu m & $3.955$~\textmu m & 0.85 \\
    MIRI LRS & $6.5$~\textmu m & $6.6$~\textmu m & 0.91 \\
    MIRI LRS & $13.0$~\textmu m & $13.1$~\textmu m & 0.96 \\
    \enddata
\end{deluxetable}

\begin{figure*}
    \includegraphics[width=\linewidth]{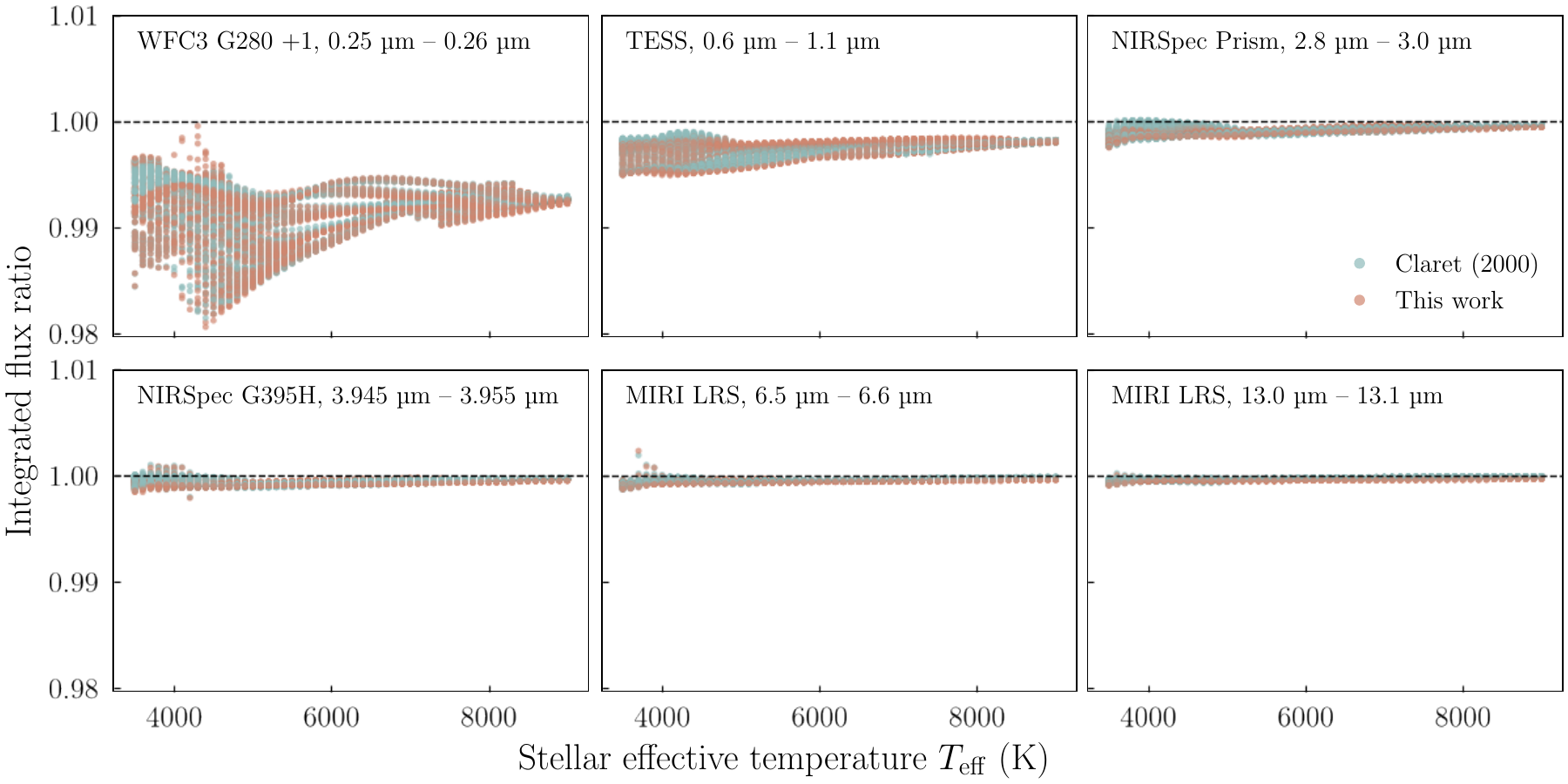}
    \caption{Comparison of the integrated intensity of the \citet{Claret2000} limb darkening law and our new limb darkening law to the integrated intensity of the stellar model flux. The dashed black line indicates a ratio of unity, where the model's integrated intensity matches that of the limb darkening profile. Our new limb darkening law performs similarly to the \citet{Claret2000} one by this metric.}
    \label{fig:fluxcons_compare}
\end{figure*}

We additionally compare how our law and the \citet{Claret2000} law perform in terms of the disk-integrated flux. A perfectly-reproducing limb darkening profile should also perfectly reproduce the disk-integrated flux of the input model. In Figure~\ref{fig:fluxcons_compare} we show how well the two laws reproduce the input model's integrated flux by plotting the ratio of the limb darkening intensity profile's flux to that of the input model. Our law and the \citet{Claret2000} law perform similarly, usually underpredicting the total flux. At wavelengths longer than 1~\textmu m, both limb darkening laws reproduce the disk-integrated flux of the stellar model to within $< 1\%$; in the worst case, at the bluest wavelength band, the error is not more than about 2\%.

\subsection{Comparison across stellar atmosphere models}

\begin{figure}[t!]
    \centering%
    \includegraphics[width=\linewidth]{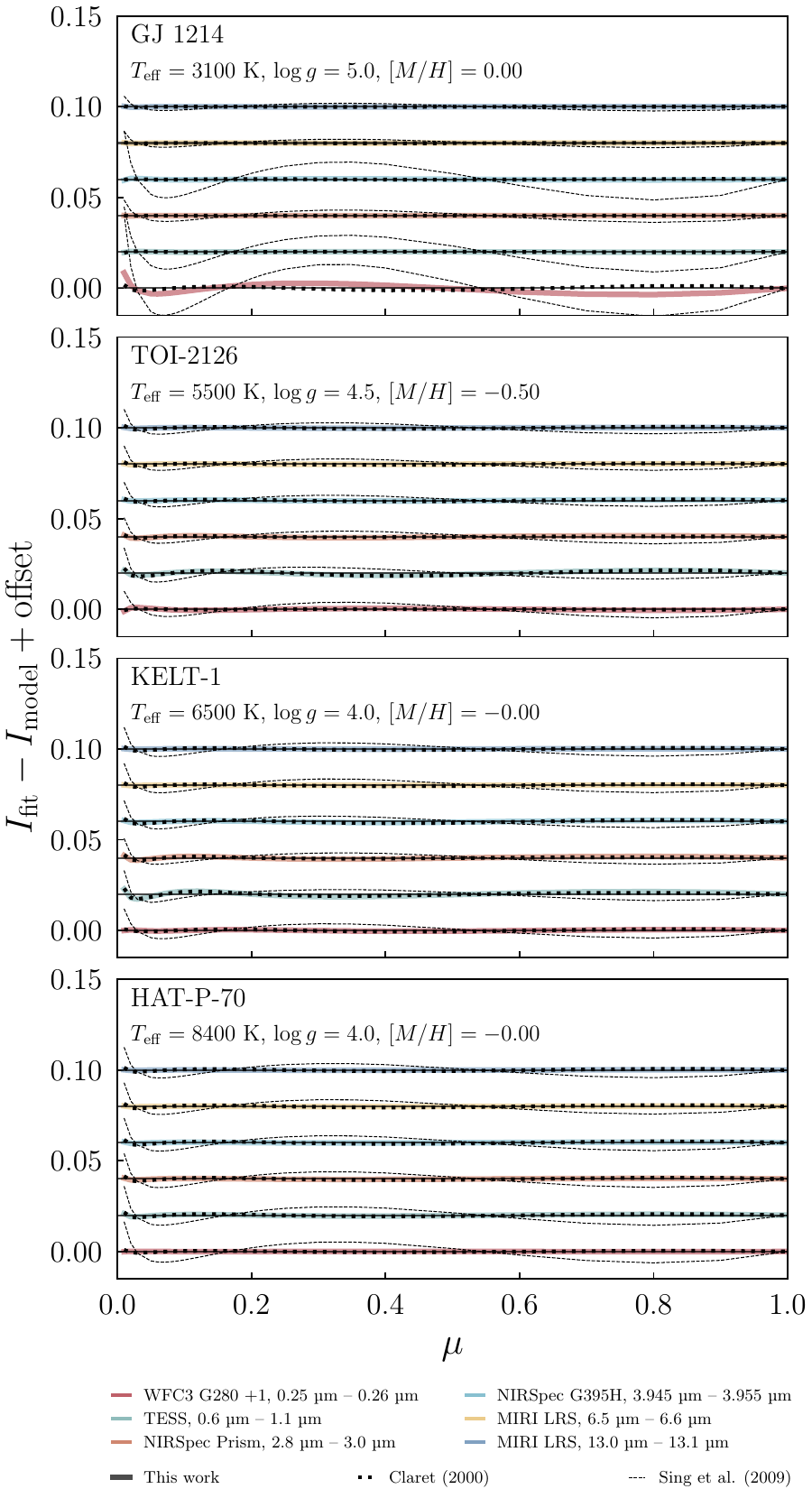}
    \caption{Comparison of the accuracies of our new limb darkening law, the \citet{Claret2000} four-parameter law, and the \citet{Sing+2009} three-parameter law against model intensities from the nearest MPS-ATLAS Set 2 \citep[plane-parallel;][]{Kostogryz+2022,Kostogryz+2023} model in a variety of wavebands for four exoplanet-hosting stars. Each panel shows results for the star indicated by the text with parameters rounded from those given in Table~\ref{tbl:params}. Residuals are absolute but offset for each waveband to avoid visual overlap; each zero point is indicated by a solid, black line. Our limb darkening law (solid, colored lines) shows good agreement with the models and performs similarly to the \citet{Claret2000} law (dotted, black lines). The \citet{Sing+2009} law (dashed, black lines) has the largest residuals near the limb, as expected.}
    \label{fig:residuals-mps2}
\end{figure}

\begin{figure}[t!]
    \centering%
    \includegraphics[width=\linewidth]{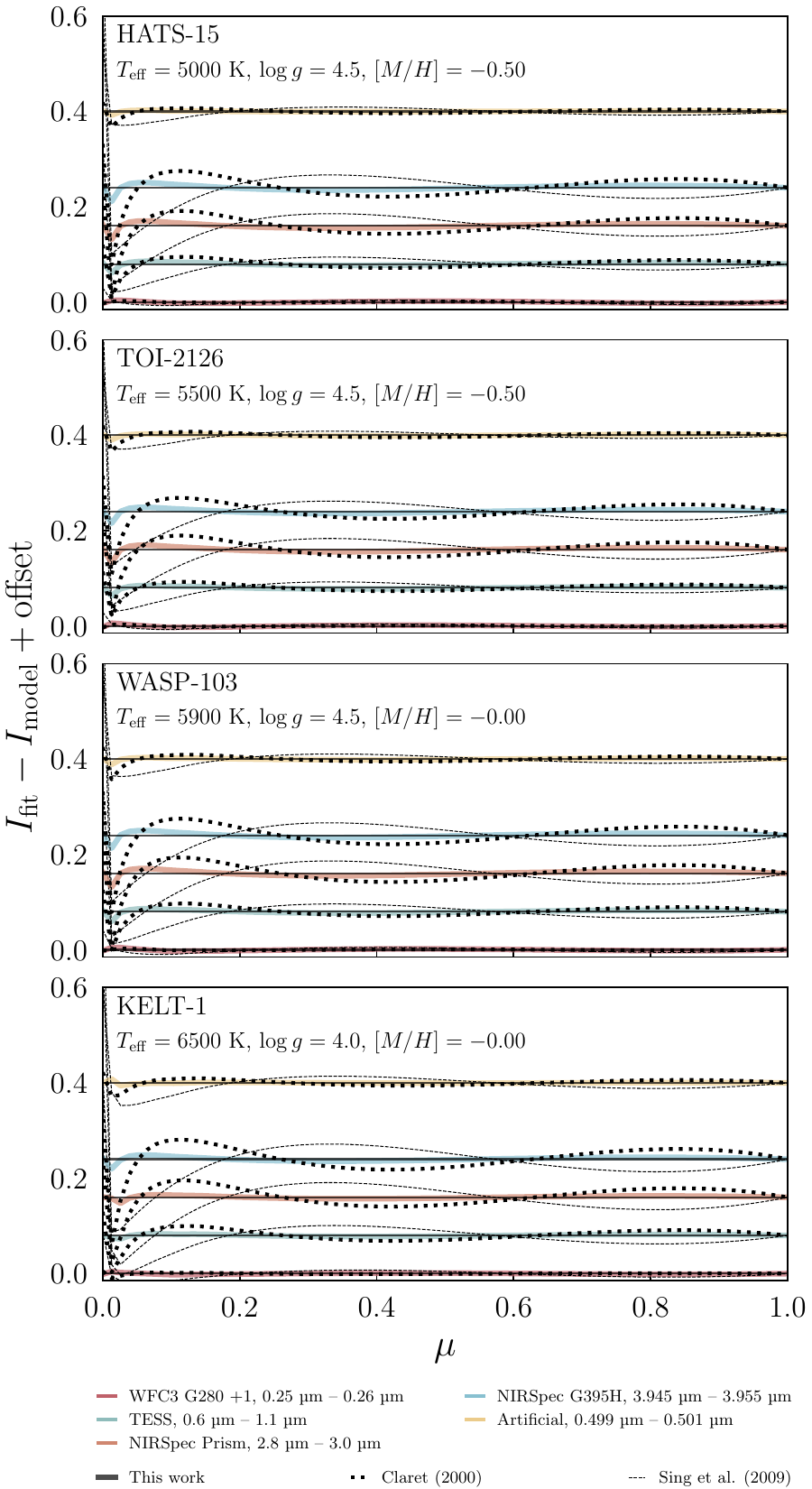}
    \caption{Same as Figure~\ref{fig:residuals-mps2} for the PHOENIX \citep[one-dimensional spherical][]{Husser+2013} model grid. As explained in the text, we rescale $\mu$ according to the value of $\mu_\text{eff}$ computed by \citet{Sing+2026}, which is based on the model optical depth at 0.5~\textmu m. At longer wavelengths, this will no longer be accurate, which causes very large residuals for all models approaching the limb; so we plot residuals for an additional, artificial bandpass centered at exactly 0.5~\textmu m to make a fairer comparison. We additionally expand the vertical range of the plot compared to Figures~\ref{fig:residuals-mps2} and \ref{fig:residuals-stagger} for visual clarity. Our limb darkening law (solid, colored lines) has smaller residuals near the limb than either the \citet{Claret2000} or the \citet{Sing+2009} laws, but, since the model intensities may be suspect in the redder wavebands, we are cautious about the interpretation of any residuals on this plot.}
    \label{fig:residuals-phoenix}
\end{figure}

\begin{figure}
    \centering
    \includegraphics[width=\linewidth]{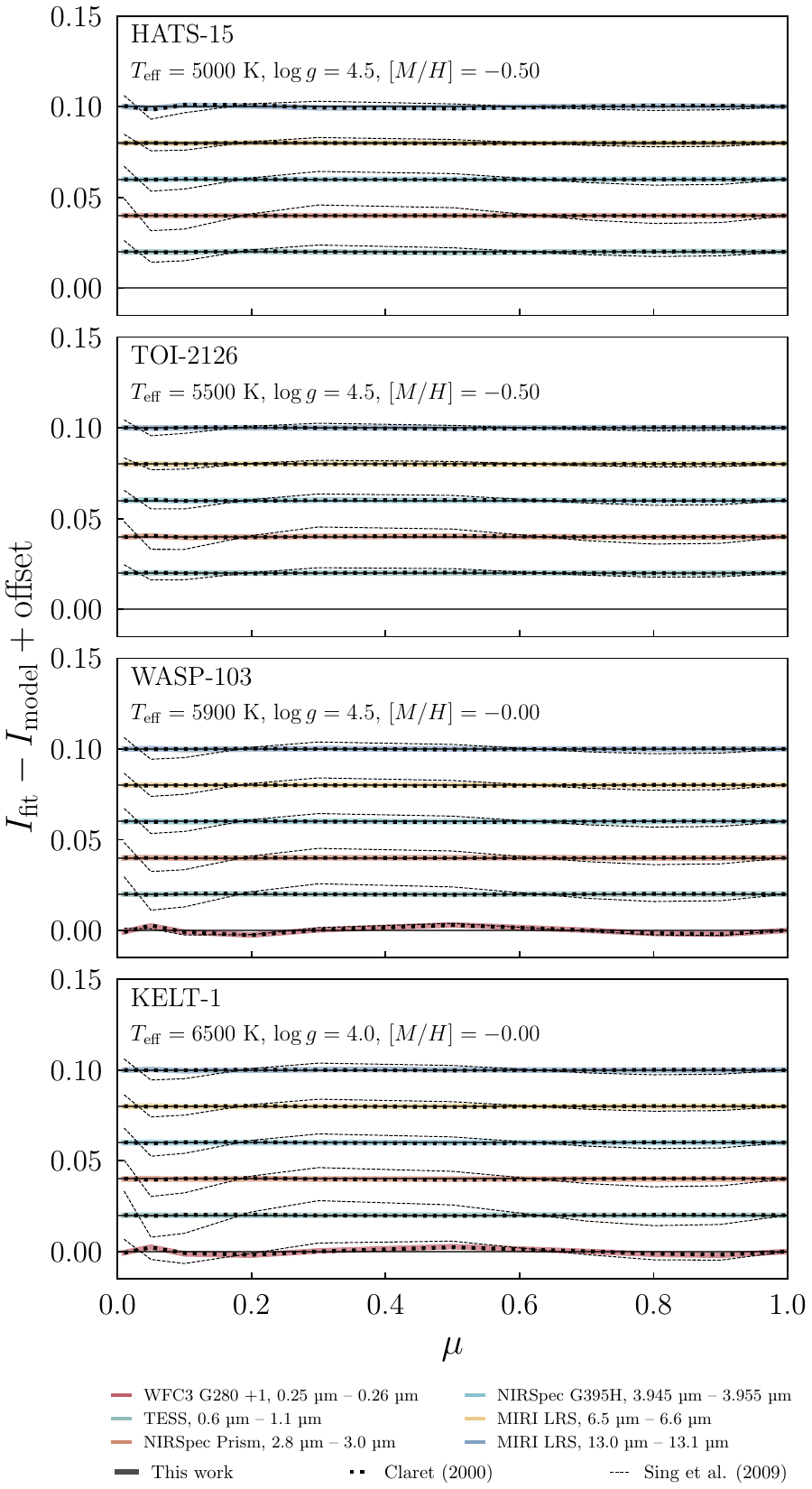}
    \caption{Same as Figure~\ref{fig:residuals-mps2} for the Stagger \citep[three-dimensional;][]{Magic+2013} model grid. Missing lines correspond to cases for which the model intensities are non-monotonic, which only occurs for the bluest waveband and hottest stars in this sample. Our limb darkening law performs similarly to the \citet{Claret2000} law and has lower residuals than the \citet{Sing+2009} law near the limb.}
    \label{fig:residuals-stagger}
\end{figure}

\noindent We now turn to comparing the accuracy of the new limb darkening parameterization across several stellar atmosphere models: MPS-ATLAS \citep{Kostogryz+2022,Kostogryz+2023}, PHOENIX \citep{Husser+2013}, and Stagger \citep{Magic+2013}. \citet{Sing+2026} details how intensity profiles near the limb of the stellar disk can differ significantly between models that are plane-parallel (i.e., MPS-ATLAS), one-dimensional spherical (i.e., PHOENIX), and three-dimensional (i.e., Stagger). In Figure~\ref{fig:residuals-mps2}, we compare the residuals of the best fit intensity models from our proposed limb darkening law, the \citet{Claret2000} four-parameter law, and the \citet{Sing+2009} three-parameter law to the ``true'' intensity from the nearest MPS-ATLAS model; we do the same for PHOENIX in Figure~\ref{fig:residuals-phoenix} and Stagger in Figure~\ref{fig:residuals-stagger}.


For the purposes of this test, we chose several exoplanet-hosting stars. We selected several stars with \textit{Gaia} \citep{gaia1,gaia2} GSP-Phot values of effective temperature $T_\mathrm{eff}$, surface gravity $\log{g}$, and metallicity $\left[M/H\right]$ and indicated variation due to planetary transits (those in the \textit{Gaia} DR3 database table \texttt{vari\_planetary\_transit}). Two additional systems were selected that did not have \textit{Gaia} GSP-Phot values to extend the range of $T_\text{eff}$ covered by the example stars. Instead of interpolating model spectra, we round the stellar parameters and choose the nearest available stellar model, which we access using the \texttt{exotic-ld} Python interface \citep{Grant+2024}; this is particularly important for the Stagger model grid, since it has sparse coverage. We select HATS\=/15, TOI\=/2126, WASP\=/103, and KELT\=/1 for the PHOENIX and Stagger model grids, which span $T_\mathrm{eff}$ from about 5000~K to about 6500~K; for MPS-ATLAS, we show GJ~1214, TOI\=/2126, KELT\=/1, and HAT\=/P\=/70, which span a broader range in $T_\mathrm{eff}$ from about 3000~K to about 8500~K. The original values of the stellar parameters and their sources are given in Table~\ref{tbl:params}.

\begin{deluxetable}{lRRR}
    \caption{Stellar parameters used in test cases described in the text. The input to \texttt{exotic-ld} was rounded based on these values. \label{tbl:params}}
    \tablehead{\colhead{System} & \colhead{$T_\mathrm{eff}$ (K)} & \colhead{$\log{g}$} & \colhead{$\left[M/H\right]$}}
    \startdata
    GJ~1214\tablenotemark{\scriptsize a} & 3101 & 5.0286 & 0.24 \\
    HATS\=/15\tablenotemark{\scriptsize b} & 4989.206 & 4.3489 & -0.3504 \\
    TOI\=/2126\tablenotemark{\scriptsize b} & 5498.4355 & 4.493 & -0.2866 \\
    WASP\=/103\tablenotemark{\scriptsize b} & 5902.4565 & 4.3472 & -0.1802 \\
    KELT\=/1\tablenotemark{\scriptsize b} & 6506.252 & 4.1801 & -0.0421 \\
    HAT\=/P\=/70\tablenotemark{\scriptsize c} & 8450 & 4.181 & -0.0590 \\
    \enddata
    \tablenotetext{\scriptstyle a}{Parameters from \citet{Mahajan+2024}}
    \tablenotetext{\scriptstyle b}{Parameters from \textit{Gaia} DR3 GSP-Phot fitting \citep{gaia1,gaia2}}
    \tablenotetext{\scriptstyle c}{Parameters from \citet{Zhou+2019}}
\end{deluxetable}

In the case of the PHOENIX model grid, we follow the recommendation of \citet{Sing+2026} and rescale the values of $\mu$, using the corresponding value of $\mu_\mathrm{eff}$ (a cutoff value of $\mu$ that corrects for the difference in apparent stellar radius) from their provided machine-readable Table~A1. We also do not display any residuals in the figures if the model intensity is non-monotonic, since this is expected to be unphysical \citep{Kipping2016}. This occurs for the PHOENIX grid at long wavelengths. As explained by \citet{Sing+2026}, the values of $\mu_\mathrm{eff}$ they derive are based on optical depth values that are only specified at 0.5~\textmu m by \citet{Husser+2013} in our chosen effective temperature regime; as the simulated bandpass moves to longer wavelengths, we should expect that the corresponding intensity profiles, even rescaled, are less accurate.

The model intensity profiles for the two coolest stars in our sample, HATS\=/15 and TOI\=/2126, have limb brightening at short wavelengths when computed using the Stagger model grid; these residuals are not shown in the figure.


\section{Implementation}
\label{sec:implementation}

\subsection{Practical use of the new intensity model}

\noindent \citet{Sing+2009} recommends fitting their limb darkening profile only for values $\mu > \mu_\text{min}$; with our new limb darkening law, no $\mu_\text{min}$ is required, since our law reproduces intensities well over the entire stellar disk, including at the limb.

Another advantage of our prescription is that no new fitting code or procedure is needed. We recommend fitting in the reparameterized $u_i$ space, which is box-bounded on $\left[0, 1\right]$; widely-available tools like SciPy \citep{scipy} \texttt{curve\_fit} can handle these bounds easily and work well in practice.

\subsection{Modeling transits}

\noindent \citet{Pal2012} introduces a method for computing transit light curves using Green's theorem to convert a double integral over the overlapping projected areas of the transiting bodies to a single integral over the bounding curve of the overlapping region. If that method is to be applied with our new limb darkening parameterization, then scalar functions $M_n\!\left(x, y\right)$, $L_n\!\left(x, y\right)$ satisfying
\begin{equation}
    \partial_x M_n\!\left(x, y\right) - \partial_y L_n\!\left(x, y\right) = \mu^{n/4},
\end{equation}
with $n$ a positive integer, are required. $x$ and $y$ are the usual Cartesian coordinates on the plane of the sky, normalized such that the edge of the star corresponds to $x^2 + y^2 = 1$. In the equations below, let $r^2 = x^2 + y^2$, so $\mu = \sqrt{1 - r^2}$. The functions $L_n\!\left(x, y\right)$ and $M_n\!\left(x, y\right)$ needed to apply the \citet{Pal2012} method are
\begin{align}
    L_n\!\left(x, y\right) &= \frac{8 L_0}{\left(8 + n\right) r^2} \left[1 - \left(1 - r^2\right)^{1+n/8}\right] \\
    M_n\!\left(x, y\right) &= \frac{8 M_0}{\left(8 + n\right) r^2} \left[1 - \left(1 - r^2\right)^{1+n/8}\right].
\end{align}
where
\begin{align}
    L_0\!\left(x, y\right) &= -\frac{1}{2} y \\
    M_0\!\left(x, y\right) &= +\frac{1}{2} x.
\end{align}
We can easily verify that these equations yield
\begin{equation}
    \partial_x M_n\!\left(x, y\right) - \partial_y L_n\!\left(x, y\right) = \left(1 - r^2\right)^{n/8} = \mu^{n/4}.
\end{equation}

\section{Summary}
\label{sec:summary}

\noindent We have derived a new stellar limb darkening law that performs as well as or better than the law of \citet{Claret2000} with the same number of free parameters. By construction, this law meets the three physical validity criteria in Equations~\eqref{eqn:cond1}, \eqref{eqn:cond2}, and \eqref{eqn:cond3} for all values of the coefficients $a_i$. We also derive a sampling procedure for normalized and bounded coefficients $x_i$ that uninformatively sample the entire parameter space of our intensity profile. We recommend that our new law be used when the intensity profile near the limb of the star is of scientific interest and in place of the \citet{Claret2000} law when parameter exploration with MCMC is required.

\begin{acknowledgements}
    This material is based upon work supported by the National Aeronautics and Space Administration under Grant No. 80NSSC25K7159 issued through the Exoplanets Research Program (XRP). This research has made use of the NASA Exoplanet Archive, which is operated by the California Institute of Technology, under contract with the National Aeronautics and Space Administration under the Exoplanet Exploration Program. This work has made use of data from the European Space Agency (ESA) mission \textit{Gaia} (\url{https://www.cosmos.esa.int/gaia}), processed by the \textit{Gaia} Data Processing and Analysis Consortium (DPAC, \url{https://www.cosmos.esa.int/web/gaia/dpac/consortium}). Funding for the DPAC has been provided by national institutions, in particular the institutions participating in the \textit{Gaia} Multilateral Agreement.
\end{acknowledgements}

\bibliographystyle{aasjournalv7.1}
\bibliography{biblio}

@ARTICLE{Pal2012,
       author = {{P{\'a}l}, Andr{\'a}s.},
        title = "{Light-curve modelling for mutual transits}",
      journal = {\mnras},
         year = 2012,
        month = feb,
       volume = {420},
       number = {2},
        pages = {1630-1635},
          doi = {10.1111/j.1365-2966.2011.20151.x},
archivePrefix = {arXiv},
       eprint = {1111.1741},
 primaryClass = {astro-ph.EP},
       adsurl = {https://ui.adsabs.harvard.edu/abs/2012MNRAS.420.1630P}
}

@ARTICLE{Kipping2013,
       author = {{Kipping}, David M.},
        title = "{Efficient, uninformative sampling of limb darkening coefficients for two-parameter laws}",
      journal = {\mnras},
         year = 2013,
        month = nov,
       volume = {435},
       number = {3},
        pages = {2152-2160},
          doi = {10.1093/mnras/stt1435},
archivePrefix = {arXiv},
       eprint = {1308.0009},
 primaryClass = {astro-ph.SR},
       adsurl = {https://ui.adsabs.harvard.edu/abs/2013MNRAS.435.2152K}
}

@ARTICLE{Kipping2016,
       author = {{Kipping}, David M.},
        title = "{Efficient, uninformative sampling of limb-darkening coefficients for a three-parameter law}",
      journal = {\mnras},
         year = 2016,
        month = jan,
       volume = {455},
       number = {2},
        pages = {1680-1690},
          doi = {10.1093/mnras/stv2379},
archivePrefix = {arXiv},
       eprint = {1509.03483},
 primaryClass = {astro-ph.SR},
       adsurl = {https://ui.adsabs.harvard.edu/abs/2016MNRAS.455.1680K}
}

@ARTICLE{Grant+2024,
       author = {{Grant}, David and {Wakeford}, Hannah},
        title = "{ExoTiC-LD: thirty seconds to stellar limb-darkening coefficients}",
      journal = {The Journal of Open Source Software},
         year = 2024,
        month = aug,
       volume = {9},
       number = {100},
          eid = {6816},
        pages = {6816},
          doi = {10.21105/joss.06816},
archivePrefix = {arXiv},
       eprint = {2408.10341},
 primaryClass = {astro-ph.IM},
       adsurl = {https://ui.adsabs.harvard.edu/abs/2024JOSS....9.6816G}
}

@ARTICLE{Kostogryz+2023,
       author = {{Kostogryz}, N. and {Shapiro}, A.~I. and {Witzke}, V. and {Grant}, D. and {Wakeford}, H.~R. and {Stevenson}, K.~B. and {Solanki}, S.~K. and {Gizon}, L.},
        title = "{MPS-ATLAS Library of Stellar Model Atmospheres and Spectra}",
      journal = {Research Notes of the American Astronomical Society},
         year = 2023,
        month = mar,
       volume = {7},
       number = {3},
          eid = {39},
        pages = {39},
          doi = {10.3847/2515-5172/acc180},
archivePrefix = {arXiv},
       eprint = {2303.02685},
 primaryClass = {astro-ph.SR},
       adsurl = {https://ui.adsabs.harvard.edu/abs/2023RNAAS...7...39K}
}

@ARTICLE{Kostogryz+2022,
       author = {{Kostogryz}, N.~M. and {Witzke}, V. and {Shapiro}, A.~I. and {Solanki}, S.~K. and {Maxted}, P.~F.~L. and {Kurucz}, R.~L. and {Gizon}, L.},
        title = "{Stellar limb darkening. A new MPS-ATLAS library for Kepler, TESS, CHEOPS, and PLATO passbands}",
      journal = {\aap},
         year = 2022,
        month = oct,
       volume = {666},
          eid = {A60},
        pages = {A60},
          doi = {10.1051/0004-6361/202243722},
archivePrefix = {arXiv},
       eprint = {2206.06641},
 primaryClass = {astro-ph.SR},
       adsurl = {https://ui.adsabs.harvard.edu/abs/2022A&A...666A..60K}
}

@ARTICLE{Claret2000,
       author = {{Claret}, A.},
        title = "{A new non-linear limb-darkening law for LTE stellar atmosphere models. Calculations for -5.0 <= log[M/H] <= +1, 2000 K <= T$_{eff}$ <= 50000 K at several surface gravities}",
      journal = {\aap},
         year = 2000,
        month = nov,
       volume = {363},
        pages = {1081-1190},
       adsurl = {https://ui.adsabs.harvard.edu/abs/2000A&A...363.1081C}
}

@ARTICLE{Espinoza+2015,
       author = {{Espinoza}, N{\'e}stor and {Jord{\'a}n}, Andr{\'e}s},
        title = "{Limb darkening and exoplanets: testing stellar model atmospheres and identifying biases in transit parameters}",
      journal = {\mnras},
         year = 2015,
        month = jun,
       volume = {450},
       number = {2},
        pages = {1879-1899},
          doi = {10.1093/mnras/stv744},
archivePrefix = {arXiv},
       eprint = {1503.07020},
 primaryClass = {astro-ph.EP},
       adsurl = {https://ui.adsabs.harvard.edu/abs/2015MNRAS.450.1879E}
}

@ARTICLE{Sing2010,
       author = {{Sing}, D.~K.},
        title = "{Stellar limb-darkening coefficients for CoRot and Kepler}",
      journal = {\aap},
         year = 2010,
        month = feb,
       volume = {510},
          eid = {A21},
        pages = {A21},
          doi = {10.1051/0004-6361/200913675},
archivePrefix = {arXiv},
       eprint = {0912.2274},
 primaryClass = {astro-ph.EP},
       adsurl = {https://ui.adsabs.harvard.edu/abs/2010A&A...510A..21S}
}

@ARTICLE{Klinglesmith+1970,
       author = {{Klinglesmith}, D.~A. and {Sobieski}, S.},
        title = "{Nonlinear Limb Darkening for Early-Type Stars}",
      journal = {\aj},
         year = 1970,
        month = mar,
       volume = {75},
        pages = {175-182},
          doi = {10.1086/110960},
       adsurl = {https://ui.adsabs.harvard.edu/abs/1970AJ.....75..175K}
}

@INCOLLECTION{Kopal1946,
       author = {{Kopal}, Zdenek},
        title = "{An introduction to the study of eclipsing variables}",
    booktitle = {Harvard Observatory Monographs},
         year = 1946,
       volume = {6},
        pages = {1},
       adsurl = {https://ui.adsabs.harvard.edu/abs/1946HarMo...6....1K}
}

@ARTICLE{vantVeer1960,
       author = {{van't Veer}, F.},
        title = "{L'Assombrissement Centre-Bord des Etoiles}",
      journal = {Recherches Astronomiques de l'Observatoire d'Utrecht},
         year = 1960,
        month = jan,
       volume = {14},
        pages = {1-82},
       adsurl = {https://ui.adsabs.harvard.edu/abs/1960RAOU...14R...1V}
}

@ARTICLE{batman,
       author = {{Kreidberg}, Laura},
        title = "{batman: BAsic Transit Model cAlculatioN in Python}",
      journal = {\pasp},
         year = 2015,
        month = nov,
       volume = {127},
       number = {957},
        pages = {1161},
          doi = {10.1086/683602},
archivePrefix = {arXiv},
       eprint = {1507.08285},
 primaryClass = {astro-ph.EP},
       adsurl = {https://ui.adsabs.harvard.edu/abs/2015PASP..127.1161K}
}

@ARTICLE{Kopal1950,
       author = {{Kopal}, Zdenek},
        title = "{Detailed effects of limb darkening upon light and velocity curves of close binary systems}",
      journal = {Harvard College Observatory Circular},
         year = 1950,
        month = jan,
       volume = {454},
        pages = {1-12},
       adsurl = {https://ui.adsabs.harvard.edu/abs/1950HarCi.454....1K}
}

@ARTICLE{DiazCordoves+1992,
       author = {{Diaz-Cordoves}, J. and {Gimenez}, A.},
        title = "{A new nonlinear approximation to the limb-darkening of hot stars}",
      journal = {\aap},
         year = 1992,
        month = jun,
       volume = {259},
       number = {1},
        pages = {227-231},
       adsurl = {https://ui.adsabs.harvard.edu/abs/1992A&A...259..227D}
}

@ARTICLE{Claret+2003,
       author = {{Claret}, A. and {Hauschildt}, P.~H.},
        title = "{The limb-darkening for spherically symmetric NextGen model atmospheres: A-G main-sequence and sub-giant stars}",
      journal = {\aap},
         year = 2003,
        month = dec,
       volume = {412},
        pages = {241-248},
          doi = {10.1051/0004-6361:20031405},
       adsurl = {https://ui.adsabs.harvard.edu/abs/2003A&A...412..241C}
}

@ARTICLE{Sing+2026,
       author = {{Sing}, David K. and {Lothringer}, Joshua D. and {Valenti}, Jeff A. and {Allen}, Natalie H. and {Bennett}, Katherine A. and {Gasc{\'o}n}, Carlos and {Mak}, Mei Ting and {McCreery}, Patrick and {Mukherjee}, Sagnick and {Ramos Rosado}, Lakeisha M. and et al.},
        title = "{A JWST Transiting Survey of FGK Stellar Limb Darkening: Empirical Evidence for Quadratic Laws and Atmospheric Model Comparisons}",
      journal = {\aj},
         year = 2026,
        month = nov,
       volume = {172},
       number = {5},
          eid = {248},
        pages = {248},
          doi = {10.3847/1538-3881/aea21e},
archivePrefix = {arXiv},
       eprint = {2609.00263},
 primaryClass = {astro-ph.EP},
       adsurl = {https://ui.adsabs.harvard.edu/abs/2026AJ....172..248S}
}

@ARTICLE{Magic+2013,
       author = {{Magic}, Z. and {Collet}, R. and {Asplund}, M. and {Trampedach}, R. and {Hayek}, W. and {Chiavassa}, A. and {Stein}, R.~F. and {Nordlund}, {\r{A}}.},
        title = "{The Stagger-grid: A grid of 3D stellar atmosphere models. I. Methods and general properties}",
      journal = {\aap},
         year = 2013,
        month = sep,
       volume = {557},
          eid = {A26},
        pages = {A26},
          doi = {10.1051/0004-6361/201321274},
archivePrefix = {arXiv},
       eprint = {1302.2621},
 primaryClass = {astro-ph.SR},
       adsurl = {https://ui.adsabs.harvard.edu/abs/2013A&A...557A..26M}
}

@ARTICLE{Magic+2015,
       author = {{Magic}, Z. and {Chiavassa}, A. and {Collet}, R. and {Asplund}, M.},
        title = "{The Stagger-grid: A grid of 3D stellar atmosphere models. IV. Limb darkening coefficients}",
      journal = {\aap},
         year = 2015,
        month = jan,
       volume = {573},
          eid = {A90},
        pages = {A90},
          doi = {10.1051/0004-6361/201423804},
archivePrefix = {arXiv},
       eprint = {1403.3487},
 primaryClass = {astro-ph.SR},
       adsurl = {https://ui.adsabs.harvard.edu/abs/2015A&A...573A..90M}
}

@ARTICLE{Husser+2013,
       author = {{Husser}, T.-O. and {Wende-von Berg}, S. and {Dreizler}, S. and {Homeier}, D. and {Reiners}, A. and {Barman}, T. and {Hauschildt}, P.~H.},
        title = "{A new extensive library of PHOENIX stellar atmospheres and synthetic spectra}",
      journal = {\aap},
         year = 2013,
        month = may,
       volume = {553},
          eid = {A6},
        pages = {A6},
          doi = {10.1051/0004-6361/201219058},
archivePrefix = {arXiv},
       eprint = {1303.5632},
 primaryClass = {astro-ph.SR},
       adsurl = {https://ui.adsabs.harvard.edu/abs/2013A&A...553A...6H}
}

@ARTICLE{Sing+2009,
       author = {{Sing}, D.~K. and {D{\'e}sert}, J.-M. and {Lecavelier Des Etangs}, A. and {Ballester}, G.~E. and {Vidal-Madjar}, A. and {Parmentier}, V. and {Hebrard}, G. and {Henry}, G.~W.},
        title = "{Transit spectrophotometry of the exoplanet HD 189733b. I. Searching for water but finding haze with HST NICMOS}",
      journal = {\aap},
         year = 2009,
        month = oct,
       volume = {505},
       number = {2},
        pages = {891-899},
          doi = {10.1051/0004-6361/200912776},
archivePrefix = {arXiv},
       eprint = {0907.4991},
 primaryClass = {astro-ph.EP},
       adsurl = {https://ui.adsabs.harvard.edu/abs/2009A&A...505..891S}
}

@ARTICLE{gaia1,
       author = {{Gaia Collaboration} and {Prusti}, T. and {de Bruijne}, J.~H.~J. and {Brown}, A.~G.~A. and {Vallenari}, A. and {Babusiaux}, C. and {Bailer-Jones}, C.~A.~L. and {Bastian}, U. and {Biermann}, M. and {Evans}, D.~W. and {Eyer}, L. and {Jansen}, F. and {Jordi}, C. and {Klioner}, S.~A. and {Lammers}, U. and {Lindegren}, L. and {Luri}, X. and {Mignard}, F. and {Milligan}, D.~J. and {Panem}, C. and {Poinsignon}, V. and {Pourbaix}, D. and {Randich}, S. and {Sarri}, G. and {Sartoretti}, P. and {Siddiqui}, H.~I. and {Soubiran}, C. and {Valette}, V. and {van Leeuwen}, F. and {Walton}, N.~A. and {Aerts}, C. and {Arenou}, F. and {Cropper}, M. and {Drimmel}, R. and {H{\o}g}, E. and {Katz}, D. and {Lattanzi}, M.~G. and {O'Mullane}, W. and {Grebel}, E.~K. and {Holland}, A.~D. and {Huc}, C. and {Passot}, X. and {Bramante}, L. and {Cacciari}, C. and {Casta{\~n}eda}, J. and {Chaoul}, L. and {Cheek}, N. and {De Angeli}, F. and {Fabricius}, C. and {Guerra}, R. and {Hern{\'a}ndez}, J. and {Jean-Antoine-Piccolo}, A. and {Masana}, E. and {Messineo}, R. and {Mowlavi}, N. and {Nienartowicz}, K. and {Ord{\'o}{\~n}ez-Blanco}, D. and {Panuzzo}, P. and {Portell}, J. and {Richards}, P.~J. and {Riello}, M. and {Seabroke}, G.~M. and {Tanga}, P. and {Th{\'e}venin}, F. and {Torra}, J. and {Els}, S.~G. and {Gracia-Abril}, G. and {Comoretto}, G. and {Garcia-Reinaldos}, M. and {Lock}, T. and {Mercier}, E. and {Altmann}, M. and {Andrae}, R. and {Astraatmadja}, T.~L. and {Bellas-Velidis}, I. and {Benson}, K. and {Berthier}, J. and {Blomme}, R. and {Busso}, G. and {Carry}, B. and {Cellino}, A. and {Clementini}, G. and {Cowell}, S. and {Creevey}, O. and {Cuypers}, J. and {Davidson}, M. and {De Ridder}, J. and {de Torres}, A. and {Delchambre}, L. and {Dell'Oro}, A. and {Ducourant}, C. and {Fr{\'e}mat}, Y. and {Garc{\'\i}a-Torres}, M. and {Gosset}, E. and {Halbwachs}, J.-L. and {Hambly}, N.~C. and {Harrison}, D.~L. and {Hauser}, M. and {Hestroffer}, D. and {Hodgkin}, S.~T. and {Huckle}, H.~E. and {Hutton}, A. and {Jasniewicz}, G. and {Jordan}, S. and {Kontizas}, M. and {Korn}, A.~J. and {Lanzafame}, A.~C. and {Manteiga}, M. and {Moitinho}, A. and {Muinonen}, K. and {Osinde}, J. and {Pancino}, E. and {Pauwels}, T. and {Petit}, J.-M. and {Recio-Blanco}, A. and {Robin}, A.~C. and {Sarro}, L.~M. and {Siopis}, C. and {Smith}, M. and {Smith}, K.~W. and {Sozzetti}, A. and {Thuillot}, W. and {van Reeven}, W. and {Viala}, Y. and {Abbas}, U. and {Abreu Aramburu}, A. and {Accart}, S. and {Aguado}, J.~J. and {Allan}, P.~M. and {Allasia}, W. and {Altavilla}, G. and {{\'A}lvarez}, M.~A. and {Alves}, J. and {Anderson}, R.~I. and {Andrei}, A.~H. and {Anglada Varela}, E. and {Antiche}, E. and {Antoja}, T. and {Ant{\'o}n}, S. and {Arcay}, B. and {Atzei}, A. and {Ayache}, L. and {Bach}, N. and {Baker}, S.~G. and {Balaguer-N{\'u}{\~n}ez}, L. and {Barache}, C. and {Barata}, C. and {Barbier}, A. and {Barblan}, F. and {Baroni}, M. and {Barrado y Navascu{\'e}s}, D. and {Barros}, M. and {Barstow}, M.~A. and {Becciani}, U. and {Bellazzini}, M. and {Bellei}, G. and {Bello Garc{\'\i}a}, A. and {Belokurov}, V. and {Bendjoya}, P. and {Berihuete}, A. and {Bianchi}, L. and {Bienaym{\'e}}, O. and {Billebaud}, F. and {Blagorodnova}, N. and {Blanco-Cuaresma}, S. and {Boch}, T. and {Bombrun}, A. and {Borrachero}, R. and {Bouquillon}, S. and {Bourda}, G. and {Bouy}, H. and {Bragaglia}, A. and {Breddels}, M.~A. and {Brouillet}, N. and {Br{\"u}semeister}, T. and {Bucciarelli}, B. and {Budnik}, F. and {Burgess}, P. and {Burgon}, R. and {Burlacu}, A. and {Busonero}, D. and {Buzzi}, R. and {Caffau}, E. and {Cambras}, J. and {Campbell}, H. and {Cancelliere}, R. and {Cantat-Gaudin}, T. and {Carlucci}, T. and {Carrasco}, J.~M. and {Castellani}, M. and {Charlot}, P. and {Charnas}, J. and {Charvet}, P. and {Chassat}, F. and {Chiavassa}, A. and {Clotet}, M. and {Cocozza}, G. and {Collins}, R.~S. and {Collins}, P. and {Costigan}, G.},
        title = "{The Gaia mission}",
      journal = {\aap},
         year = 2016,
        month = nov,
       volume = {595},
          eid = {A1},
        pages = {A1},
          doi = {10.1051/0004-6361/201629272},
archivePrefix = {arXiv},
       eprint = {1609.04153},
 primaryClass = {astro-ph.IM},
       adsurl = {https://ui.adsabs.harvard.edu/abs/2016A&A...595A...1G}
}

@ARTICLE{gaia2,
       author = {{Gaia Collaboration} and {Vallenari}, A. and {Brown}, A.~G.~A. and {Prusti}, T. and {de Bruijne}, J.~H.~J. and {Arenou}, F. and {Babusiaux}, C. and {Biermann}, M. and {Creevey}, O.~L. and {Ducourant}, C. and {Evans}, D.~W. and {Eyer}, L. and {Guerra}, R. and {Hutton}, A. and {Jordi}, C. and {Klioner}, S.~A. and {Lammers}, U.~L. and {Lindegren}, L. and {Luri}, X. and {Mignard}, F. and {Panem}, C. and {Pourbaix}, D. and {Randich}, S. and {Sartoretti}, P. and {Soubiran}, C. and {Tanga}, P. and {Walton}, N.~A. and {Bailer-Jones}, C.~A.~L. and {Bastian}, U. and {Drimmel}, R. and {Jansen}, F. and {Katz}, D. and {Lattanzi}, M.~G. and {van Leeuwen}, F. and {Bakker}, J. and {Cacciari}, C. and {Casta{\~n}eda}, J. and {De Angeli}, F. and {Fabricius}, C. and {Fouesneau}, M. and {Fr{\'e}mat}, Y. and {Galluccio}, L. and {Guerrier}, A. and {Heiter}, U. and {Masana}, E. and {Messineo}, R. and {Mowlavi}, N. and {Nicolas}, C. and {Nienartowicz}, K. and {Pailler}, F. and {Panuzzo}, P. and {Riclet}, F. and {Roux}, W. and {Seabroke}, G.~M. and {Sordo}, R. and {Th{\'e}venin}, F. and {Gracia-Abril}, G. and {Portell}, J. and {Teyssier}, D. and {Altmann}, M. and {Andrae}, R. and {Audard}, M. and {Bellas-Velidis}, I. and {Benson}, K. and {Berthier}, J. and {Blomme}, R. and {Burgess}, P.~W. and {Busonero}, D. and {Busso}, G. and {C{\'a}novas}, H. and {Carry}, B. and {Cellino}, A. and {Cheek}, N. and {Clementini}, G. and {Damerdji}, Y. and {Davidson}, M. and {de Teodoro}, P. and {Nu{\~n}ez Campos}, M. and {Delchambre}, L. and {Dell'Oro}, A. and {Esquej}, P. and {Fern{\'a}ndez-Hern{\'a}ndez}, J. and {Fraile}, E. and {Garabato}, D. and {Garc{\'\i}a-Lario}, P. and {Gosset}, E. and {Haigron}, R. and {Halbwachs}, J.-L. and {Hambly}, N.~C. and {Harrison}, D.~L. and {Hern{\'a}ndez}, J. and {Hestroffer}, D. and {Hodgkin}, S.~T. and {Holl}, B. and {Jan{\ss}en}, K. and {Jevardat de Fombelle}, G. and {Jordan}, S. and {Krone-Martins}, A. and {Lanzafame}, A.~C. and {L{\"o}ffler}, W. and {Marchal}, O. and {Marrese}, P.~M. and {Moitinho}, A. and {Muinonen}, K. and {Osborne}, P. and {Pancino}, E. and {Pauwels}, T. and {Recio-Blanco}, A. and {Reyl{\'e}}, C. and {Riello}, M. and {Rimoldini}, L. and {Roegiers}, T. and {Rybizki}, J. and {Sarro}, L.~M. and {Siopis}, C. and {Smith}, M. and {Sozzetti}, A. and {Utrilla}, E. and {van Leeuwen}, M. and {Abbas}, U. and {{\'A}brah{\'a}m}, P. and {Abreu Aramburu}, A. and {Aerts}, C. and {Aguado}, J.~J. and {Ajaj}, M. and {Aldea-Montero}, F. and {Altavilla}, G. and {{\'A}lvarez}, M.~A. and {Alves}, J. and {Anders}, F. and {Anderson}, R.~I. and {Anglada Varela}, E. and {Antoja}, T. and {Baines}, D. and {Baker}, S.~G. and {Balaguer-N{\'u}{\~n}ez}, L. and {Balbinot}, E. and {Balog}, Z. and {Barache}, C. and {Barbato}, D. and {Barros}, M. and {Barstow}, M.~A. and {Bartolom{\'e}}, S. and {Bassilana}, J.-L. and {Bauchet}, N. and {Becciani}, U. and {Bellazzini}, M. and {Berihuete}, A. and {Bernet}, M. and {Bertone}, S. and {Bianchi}, L. and {Binnenfeld}, A. and {Blanco-Cuaresma}, S. and {Blazere}, A. and {Boch}, T. and {Bombrun}, A. and {Bossini}, D. and {Bouquillon}, S. and {Bragaglia}, A. and {Bramante}, L. and {Breedt}, E. and {Bressan}, A. and {Brouillet}, N. and {Brugaletta}, E. and {Bucciarelli}, B. and {Burlacu}, A. and {Butkevich}, A.~G. and {Buzzi}, R. and {Caffau}, E. and {Cancelliere}, R. and {Cantat-Gaudin}, T. and {Carballo}, R. and {Carlucci}, T. and {Carnerero}, M.~I. and {Carrasco}, J.~M. and {Casamiquela}, L. and {Castellani}, M. and {Castro-Ginard}, A. and {Chaoul}, L. and {Charlot}, P. and {Chemin}, L. and {Chiaramida}, V. and {Chiavassa}, A. and {Chornay}, N. and {Comoretto}, G. and {Contursi}, G. and {Cooper}, W.~J. and {Cornez}, T. and {Cowell}, S. and {Crifo}, F. and {Cropper}, M. and {Crosta}, M. and {Crowley}, C. and {Dafonte}, C. and {Dapergolas}, A. and {David}, M. and {David}, P. and {de Laverny}, P. and {De Luise}, F. and {De March}, R.},
        title = "{Gaia Data Release 3. Summary of the content and survey properties}",
      journal = {\aap},
         year = 2023,
        month = jun,
       volume = {674},
          eid = {A1},
        pages = {A1},
          doi = {10.1051/0004-6361/202243940},
archivePrefix = {arXiv},
       eprint = {2208.00211},
 primaryClass = {astro-ph.GA},
       adsurl = {https://ui.adsabs.harvard.edu/abs/2023A&A...674A...1G}
}

@INCOLLECTION{Winn2010,
       author = {{Winn}, J.~N.},
        title = "{Exoplanet Transits and Occultations}",
    booktitle = {Exoplanets},
         year = 2010,
       editor = {{Seager}, S.},
        pages = {55-77},
          doi = {10.48550/arXiv.1001.2010},
       adsurl = {https://ui.adsabs.harvard.edu/abs/2010exop.book...55W}
}

@ARTICLE{Coulombe+2024,
       author = {{Coulombe}, Louis-Philippe and {Roy}, Pierre-Alexis and {Benneke}, Bj{\"o}rn},
        title = "{Biases in Exoplanet Transmission Spectra Introduced by Limb-darkening Parametrization}",
      journal = {\aj},
         year = 2024,
        month = nov,
       volume = {168},
       number = {5},
          eid = {227},
        pages = {227},
          doi = {10.3847/1538-3881/ad7aef},
archivePrefix = {arXiv},
       eprint = {2409.03812},
 primaryClass = {astro-ph.EP},
       adsurl = {https://ui.adsabs.harvard.edu/abs/2024AJ....168..227C}
}

@ARTICLE{Morello+2017,
       author = {{Morello}, G. and {Tsiaras}, A. and {Howarth}, I.~D. and {Homeier}, D.},
        title = "{High-precision Stellar Limb-darkening in Exoplanetary Transits}",
      journal = {\aj},
         year = 2017,
        month = sep,
       volume = {154},
       number = {3},
          eid = {111},
        pages = {111},
          doi = {10.3847/1538-3881/aa8405},
archivePrefix = {arXiv},
       eprint = {1704.08232},
 primaryClass = {astro-ph.EP},
       adsurl = {https://ui.adsabs.harvard.edu/abs/2017AJ....154..111M}
}

@ARTICLE{pytransit,
       author = {{Parviainen}, Hannu},
        title = "{PYTRANSIT: fast and easy exoplanet transit modelling in PYTHON}",
      journal = {\mnras},
         year = 2015,
        month = jul,
       volume = {450},
       number = {3},
        pages = {3233-3238},
          doi = {10.1093/mnras/stv894},
archivePrefix = {arXiv},
       eprint = {1504.07433},
 primaryClass = {astro-ph.EP},
       adsurl = {https://ui.adsabs.harvard.edu/abs/2015MNRAS.450.3233P}
}

@ARTICLE{exofast,
       author = {{Eastman}, Jason and {Gaudi}, B. Scott and {Agol}, Eric},
        title = "{EXOFAST: A Fast Exoplanetary Fitting Suite in IDL}",
      journal = {\pasp},
         year = 2013,
        month = jan,
       volume = {125},
       number = {923},
        pages = {83},
          doi = {10.1086/669497},
archivePrefix = {arXiv},
       eprint = {1206.5798},
 primaryClass = {astro-ph.IM},
       adsurl = {https://ui.adsabs.harvard.edu/abs/2013PASP..125...83E}
}

@ARTICLE{ellc,
       author = {{Maxted}, P.~F.~L.},
        title = "{ellc: A fast, flexible light curve model for detached eclipsing binary stars and transiting exoplanets}",
      journal = {\aap},
         year = 2016,
        month = jun,
       volume = {591},
          eid = {A111},
        pages = {A111},
          doi = {10.1051/0004-6361/201628579},
archivePrefix = {arXiv},
       eprint = {1603.08484},
 primaryClass = {astro-ph.IM},
       adsurl = {https://ui.adsabs.harvard.edu/abs/2016A&A...591A.111M}
}

@ARTICLE{Mahajan+2024,
       author = {{Mahajan}, Alexandra S. and {Eastman}, Jason D. and {Kirk}, James},
        title = "{Using JWST Transits and Occultations to Determine {\ensuremath{\sim}}1\% Stellar Radii and Temperatures of Low-mass Stars}",
      journal = {\apjl},
         year = 2024,
        month = mar,
       volume = {963},
       number = {2},
          eid = {L37},
        pages = {L37},
          doi = {10.3847/2041-8213/ad29f3},
archivePrefix = {arXiv},
       eprint = {2402.05991},
 primaryClass = {astro-ph.SR},
       adsurl = {https://ui.adsabs.harvard.edu/abs/2024ApJ...963L..37M}
}

@ARTICLE{Zhou+2019,
       author = {{Zhou}, G. and {Huang}, C.~X. and {Bakos}, G. {\'A}. and {Hartman}, J.~D. and {Latham}, David W. and {Quinn}, S.~N. and {Collins}, K.~A. and {Winn}, J.~N. and {Wong}, I. and {Kov{\'a}cs}, G. and et al.},
        title = "{Two New HATNet Hot Jupiters around A Stars and the First Glimpse at the Occurrence Rate of Hot Jupiters from TESS}",
      journal = {\aj},
         year = 2019,
        month = oct,
       volume = {158},
       number = {4},
          eid = {141},
        pages = {141},
          doi = {10.3847/1538-3881/ab36b5},
archivePrefix = {arXiv},
       eprint = {1906.00462},
 primaryClass = {astro-ph.EP},
       adsurl = {https://ui.adsabs.harvard.edu/abs/2019AJ....158..141Z}
}

@InProceedings{More1978,
author="Mor{\'e}, Jorge J.",
editor="Watson, G. A.",
title="The Levenberg-Marquardt algorithm: Implementation and theory",
booktitle="Numerical Analysis",
year="1978",
publisher="Springer Berlin Heidelberg",
address="Berlin, Heidelberg",
pages="105--116",
isbn="978-3-540-35972-2"
}

@article{Branch+1999,
author = {Branch, Mary Ann and Coleman, Thomas F. and Li, Yuying},
title = {A Subspace, Interior, and Conjugate Gradient Method for Large-Scale Bound-Constrained Minimization Problems},
journal = {SIAM Journal on Scientific Computing},
volume = {21},
number = {1},
pages = {1-23},
year = {1999},
doi = {10.1137/S1064827595289108}
}

@ARTICLE{scipy,
  author  = {Virtanen, Pauli and Gommers, Ralf and Oliphant, Travis E. and
            Haberland, Matt and Reddy, Tyler and Cournapeau, David and
            Burovski, Evgeni and Peterson, Pearu and Weckesser, Warren and
            Bright, Jonathan and {van der Walt}, St{\'e}fan J. and
            Brett, Matthew and Wilson, Joshua and Millman, K. Jarrod and
            Mayorov, Nikolay and Nelson, Andrew R. J. and Jones, Eric and
            Kern, Robert and Larson, Eric and Carey, C J and
            Polat, {\.I}lhan and Feng, Yu and Moore, Eric W. and
            {VanderPlas}, Jake and Laxalde, Denis and Perktold, Josef and
            Cimrman, Robert and Henriksen, Ian and Quintero, E. A. and
            Harris, Charles R. and Archibald, Anne M. and
            Ribeiro, Ant{\^o}nio H. and Pedregosa, Fabian and
            {van Mulbregt}, Paul and {SciPy 1.0 Contributors}},
  title   = {{{SciPy} 1.0: Fundamental Algorithms for Scientific
            Computing in Python}},
  journal = {Nature Methods},
  year    = {2020},
  volume  = {17},
  pages   = {261--272},
  adsurl  = {https://rdcu.be/b08Wh},
  doi     = {10.1038/s41592-019-0686-2},
}

\appendix

\section{Derivation of parameter bounds}
\restartappendixnumbering
\label{adx:bounds}

\noindent Solving for the $a_i$ in terms of the $x_i$, we encounter the condition
\begin{equation}
    350 x_1^2 + 525 \left(-6 + x_2^2\right) + 1080 x_2 x_3 + 567 x_3^2 + 840 x_1 \left(x_2 + x_3\right) < 0
\end{equation}
necessary for the $a_i$ to be real. This condition leads to the following bounds on the parameter space for the $x_i$:
\begin{align}
    x_{1,\text{min}} &= -45 \label{eqn:x1min}\\
    x_{1,\text{max}} &= 45 \label{eqn:x1max}\\
    x_{2,\text{min}} &= -\frac{28 x_1}{15} - \frac{7}{15} \sqrt{\frac{2}{3}} \sqrt{2025 - x_1^2} \label{eqn:x2min}\\
    x_{2,\text{max}} &= -\frac{28 x_1}{15} + \frac{7}{15} \sqrt{\frac{2}{3}} \sqrt{2025 - x_1^2} \label{eqn:x2max}\\
    x_{3,\text{min}} &= -\frac{20}{189} \left(7 x_1 + 9 x_2\right) - \frac{1}{189} \sqrt{5 \left(39690 - 490 x_1^2 - 504 x_1 x_2 - 135 x_2^2\right)} \label{eqn:x3min}\\
    x_{3,\text{max}} &= -\frac{20}{189} \left(7 x_1 + 9 x_2\right) + \frac{1}{189} \sqrt{5 \left(39690 - 490 x_1^2 - 504 x_1 x_2 - 135 x_2^2\right)} \label{eqn:x3max}
\end{align}

\section{Derivation of probability distributions}
\restartappendixnumbering
\label{adx:distributions}

\noindent To ensure uniform sampling of the $x_i$ over their full parameter space, additional work is needed. The joint probability density of $x_1, x_2, x_3$ must be normalized and independent of all three parameters, so
\begin{equation}
    p\!\left(x_1, x_2, x_3\right) = \frac{1}{1400 \pi \sqrt{3}}.
    \label{eqn:joint}
\end{equation}
It is useful to write
\begin{equation}
    p\!\left(x_1, x_2, x_3\right) = p\!\left(x_1\right) p\!\left(x_2 | x_1\right) p\!\left(x_3 | x_1, x_2\right),
    \label{eqn:conditional}
\end{equation}
which follows from the definition of conditional probability. We assert that
\begin{equation}
    x_3 | x_1, x_2 \sim \mathcal{U}\!\left[x_{3,\text{min}}, x_{3,\text{max}}\right],
\end{equation}
where $\mathcal{U}\!\left[a, b\right]$ is the uniform distribution from $a$ to $b$. Therefore, the conditional probability distribution of $x_3$ is
\begin{equation}
    p\!\left(x_3 | x_1, x_2\right) = \frac{189}{2 \sqrt{5 \left(39690 - 490 x_1^2 - 504 x_1 x_2 - 135 x_2^2\right)}}.
\end{equation}
It follows from Equations~\eqref{eqn:joint} and \eqref{eqn:conditional} that
\begin{equation}
    p\!\left(x_1, x_2\right) = \left[\frac{1}{1400 \pi \sqrt{3}}\right] p\!\left(x_3 | x_1, x_2\right)^{-1} = \frac{\sqrt{5 \left(39690 - 490 x_1^2 - 504 x_1 x_2 - 135 x_2^2\right)}}{132300 \pi \sqrt{3}}.
\end{equation}
The marginal probability distribution of $x_1$ is therefore
\begin{equation}
    p\!\left(x_1\right) = \int\limits_{x_{2,\text{min}}}^{x_{2,\text{max}}} p\!\left(x_1, x_2^\prime\right) \diff x_2^\prime = \frac{2025 - x_1^2}{121500}
\end{equation}
and the corresponding cumulative distribution is
\begin{equation}
    F\!\left(x_1\right) = \int\limits_{x_{1,\text{min}}}^{x_1} p\!\left(x_1^\prime\right) \diff x_1^\prime = \frac{\left(90 - x_1\right) \left(45 + x_1\right)^2}{364500}.
\end{equation}
Let $u_1 \sim \mathcal{U}\!\left[0, 1\right]$ be a standard uniform variate; inverting $F\!\left(x_1\right) = u_1$, we find
\begin{equation}
    x_1 = 45 \left\{\cos\!\left[\frac{1}{3} \arctan\!\left(2 \sqrt{\left(1 - u_1\right) u_1}, -1 + 2 u_1\right)\right] - \sqrt{3} \sin\!\left[\frac{1}{3} \arctan\!\left(2 \sqrt{\left(1 - u_1\right) u_1}, -1 + 2 u_1\right)\right]\right\}.
    \label{eqn:x1}
\end{equation}
Next, we compute the conditional cumulative distribution of $x_2$,
\begin{align}
    F\!\left(x_2 | x_1\right) ={}& \int\limits_{x_{2,\text{min}}}^{x_2} p\!\left(x_2^\prime | x_1\right) \diff x_2^\prime = \int\limits_{x_{2,\text{min}}}^{x_2} \frac{p\!\left(x_1, x_2^\prime\right)}{p\!\left(x_1\right)} \diff x_2^\prime \\
    ={}& \frac{1}{2} + \frac{1}{\pi} \left\{\arctan\!\left[\frac{\sqrt{3} \left(28 x_1 + 15 x_2\right)}{\sqrt{5 \left(490 \left(81 - x_1^2\right) - 504 x_1 x_2 - 135 x_2^2\right)}}\right]\right. \nonumber\\
    {}&+ \left.\frac{\left(28 x_1 + 15 x_2\right) \sqrt{15 \left(490 \left(81 - x_1^2\right) - 504 x_1 x_2 - 135 x_2^2\right)}}{98 \left(2025 - x_1^2\right)}\right\}.
\end{align}
This equation does not have an analytic inverse, so we instead use the conditional probability distribution
\begin{equation}
    p\!\left(x_2 | x_1\right) = \frac{15 \sqrt{15 \left(39690 - 490 x_1^2 - 504 x_1 x_2 - 135 x_2^2\right)}}{49 \pi \left(45 - x_1\right) \left(45 + x_1\right)}
    \label{eqn:p2}
\end{equation}
and rejection sampling to obtain a value for $x_2$. Finally, we compute the conditional cumulative distribution of $x_3$,
\begin{align}
    F\!\left(x_3 | x_1, x_2\right) = \int\limits_{x_{3,\text{min}}}^{x_3} p\!\left(x_3^\prime | x_1, x_2\right) \diff x_3^\prime = \frac{1}{2} + \frac{140 x_1 + 180 x_2 + 189 x_3}{2 \sqrt{5 \left(490 \left(81 - x_1^2\right) - 504 x_1 x_2 - 135 x_2^2\right)}},
\end{align}
and invert $F\!\left(x_3 | x_1, x_2\right) = u_3$, where $u_3 \sim \mathcal{U}\!\left[0, 1\right]$ is another standard uniform variate, to find
\begin{equation}
    x_3 = \frac{1}{189} \left[-140 x_1 - 180 x_2 + \left(-1 + 2 u_3\right) \sqrt{5 \left(490 \left(81 - x_1^2\right) - 504 x_1 x_2 - 135 x_2^2\right)}\right].
    \label{eqn:x3}
\end{equation}

\end{document}